\documentclass{article}
\usepackage{graphicx} %
\usepackage[margin=1in]{geometry}
\usepackage{amsmath,amsthm,amssymb,amsfonts,bm,bbm,dsfont,physics,dirtytalk,enumitem,physics,float}
\usepackage{tikz-cd}
\usepackage{lmodern}
\usepackage{helvet}
\usepackage{mathrsfs}
\usepackage{doi}
\usepackage{hyperref}
\usepackage{algorithm}     %
\usepackage{algpseudocode} %
\usepackage[dvipsnames]{xcolor}
\usepackage{comment}
\hypersetup{
	colorlinks=true,
	urlcolor=MidnightBlue,
	linkcolor=MidnightBlue,
	citecolor=MidnightBlue,
	unicode
}
\usepackage[capitalise,nameinlink,noabbrev]{cleveref}

\newtheorem{theorem}{Theorem}
\newtheorem{lemma}[theorem]{Lemma}

\newtheorem{proposition}[theorem]{Proposition}
\newtheorem{corollary}[theorem]{Corollary}

\newtheorem{infthm}[theorem]{Informal Theorem}

\crefname{fact}{Fact}{Facts}

\theoremstyle{definition}

\newcommand{\calF}{\mathcal{F}}

\newcommand{\calY}{\mathcal{Y}}

\DeclareMathOperator{\poly}{poly}

\renewcommand{\ketbra}[2]{\ket{#1}\!\!\bra{#2}}
\renewcommand{\ket}[1]{\left|#1\right\rangle}

\newcommand{\C}{\mathbb{C}}
\newcommand{\R}{\mathbb{R}}

\newcommand{\N}{\mathbb{N}}

\newcommand{\ri}{\mathrm{i}}
\newcommand{\rd}{\mathrm{d}}
\newcommand{\eps}{\varepsilon}

\newcommand{\qht}{U_{\mathrm{QHT}}}

\newcommand{\position}{\hat{x}}
\newcommand{\momentum}{\hat{p}}
\newcommand{\fourier}{\calF}

\usepackage{thm-restate}

\newcommand{\id}{\mathbb{I}}

\DeclareMathOperator{\SUt}{SU(2)}

\begin{document}

\begin{center}
{\huge Efficient Quantum Spherical Harmonic Transform}
\\[9mm] \large

\setlength\tabcolsep{1.4em}
\begin{tabular}{ccc}
Aram W. Harrow &
Vishnu Iyer &
Siddhartha Jain\\[-1mm]
\small\slshape MIT &
\small\slshape University of Maryland &
\small\slshape UT Austin \\[3mm]
Antonio Anna Mele &
Louis Schatzki &
Alexander Schmidhuber\\[-1mm]
\small\slshape Freie Universit\"at Berlin &
\small\slshape IBM &
\small\slshape MIT
\end{tabular}

\vspace{2em}
\today
\vspace{1em}
\end{center}

\begin{abstract}
    We construct efficient quantum circuits for a fundamental transform in theoretical physics defined by the spherical harmonics. This transform switches between angular momentum labels and the spherical harmonic wavefunctions within a bandlimit $B$ up to an error $\eps$ in time $\poly(\log B, \log 1/\eps)$.

    Our starting point is the Jordan--Schwinger representation of angular momentum in terms of two quantum harmonic oscillators. We use an efficient quantum Hermite transform to switch to the position basis of each oscillator. Using the Herglotz generating function, we show that a quadratic change of coordinates in this basis allows us to reduce the remaining problem to a standard two-dimensional quantum Fourier transform.

\end{abstract}

\clearpage

\tableofcontents

\clearpage

\section{Introduction}
\label{sec:introduction}

Much of the search for applications of quantum computers involves
finding problems to which known quantum algorithmic primitives
can be applied~\cite{Dalzell2025QuantumAlgorithms,
Babbush2026GrandChallenge,Kammerlander2026Compendium}.
Despite many efforts, the list of practically relevant problems with a super-quadratic advantage remains quite small~\cite{Kammerlander2026Compendium}.
A complementary approach is to develop new primitives for
mathematical operations that are already widely used in
scientific computing~\cite{Lin2022ScientificComputation,
ChildsLiuOstrander2021}.

Spherical harmonics form an orthonormal basis of functions on the sphere and diagonalize its Laplacian. As a result, spherical harmonic transforms are used throughout physics and applied mathematics, from geophysics and cosmology to molecular calculations and the study of rotational symmetry~\cite{gorski2005healpix,THOMPSON2015316,willatt2019atom}. Just as the Fourier transform switches between position and frequency, a spherical harmonic transform switches between positions on the sphere and angular momentum labels.

These functions are ubiquitous in physics. For example, the angular parts of the eigenstates of the electron in the Hydrogen atom are exactly the spherical harmonics. This is a fundamental example of a more general phenomenon: given a spherical symmetric potential, the radial and angular coordinates can be separated and the angular eigenstates will be spherical harmonics. Hence, spherical harmonics are crucial to representing physical systems.

This paper presents a quantum algorithm for a [quantum] spherical harmonic transform (SHT). While a classical SHT is a linear transformation on a vector stored in classical memory, the quantum SHT acts on the amplitudes of a quantum state. The relation between the quantum and classical SHTs is the same as the relationship between the quantum and classical Fourier transforms, quantum and classical linear system solvers, quantum and classical Hermite transforms~\cite{hermite2025}, and other polynomial transforms~\cite{prakash2026quantumalgorithmsorthogonalpolynomial}.   The goal of an efficient SHT was first stated in literature by Zalka~\cite{zalka2004implementinghighdimensionalunitary} in an attempt to implement irreducible representations of $SU(2)$ efficiently on a quantum computer. But his approach is not known to be efficient. Efficient implementation of such irreducible representations is achieved by \cite{IyerJainJordanSomma26} with a different algorithm.

Our main result is a \emph{quantum spherical harmonic transform} (QSHT) whose gate complexity is polylogarithmic in the number of spherical harmonics and in the inverse of the allowed error.

\subsection{Problem statement}
\label{subsec:qsht-problem}

Let $Y_\ell^m$ be the standard orthonormal spherical harmonics on the unit sphere $S^2$, where $\ell\geq 0$ and $-\ell\leq m\leq\ell$ (and $\ell$ and $m$ are integers). A bandlimit $B\geq1$ restricts us to $0\leq\ell\leq B$, giving an input space of dimension $(B+1)^2$. In the continuum, the desired change of basis is simply
\[
  |\ell,m\rangle\longmapsto Y_\ell^m(\theta,\varphi).
\]
A finite quantum register cannot represent a continuous position. We therefore sample the sphere at points $(\theta_j,\varphi_k)$ with nonnegative area weights $w_{jk}$. The target transform maps an arbitrary input state to the corresponding sampled wavefunction:
\begin{equation}
  \label{eq:intro-qsht}
  \sum_{\ell=0}^{B}\sum_{m=-\ell}^{\ell}c_{\ell m}|\ell,m\rangle
  \quad\longmapsto\quad
  \sum_{j,k}\sqrt{w_{jk}}\left(
       \sum_{\ell=0}^{B}\sum_{m=-\ell}^{\ell}
       c_{\ell m}Y_\ell^m(\theta_j,\varphi_k)
       \right)|j,k\rangle.
\end{equation}
We require one circuit to approximate this map, in Euclidean norm, for \emph{every} normalized choice of coefficients $c_{\ell m}$. This is stronger than preparing each sampled spherical harmonic separately: an error bound for individual basis states need not hold for their superpositions.

There is more than one possible choice of points $\{(\theta_j,\varphi_k)\}_{j,k}$ to sample at. Common examples include Gauss-Legendre nodes and equiangular grids. These choices are appealing because they can exactly represent spherical harmonics. That is, any $f\in L^2(S^2)$ that can be exactly represented by spherical harmonics of bandlimit $B$ is completely determined by its evaluations on these grids. We will use the equiangular grid of Driscoll and Healy~\cite{DriscollHealy94}. Let $N$ be the
smallest power of two at least $2B+2$. The grid has $N^2$ addresses,
regardless of the target error. Its weights preserve inner products
exactly on the bandlimited subspace, so the map in
\cref{eq:intro-qsht} is an isometry. We give the weights in
\cref{sec:equiangular-grid}. The points themselves are easy to describe and are simply
\begin{align*}
    \theta_j=\frac{\pi j}{N},
    \qquad
    \varphi_k=\frac{2\pi k}{N},
\end{align*}
for $N$ appropriately chosen as a function of $B$. While we work with this specific grid, it is worth mentioning that our techniques could be readily adapted to many such grids.

\begin{figure}[t]
    \centering
    \includegraphics[width=\linewidth]{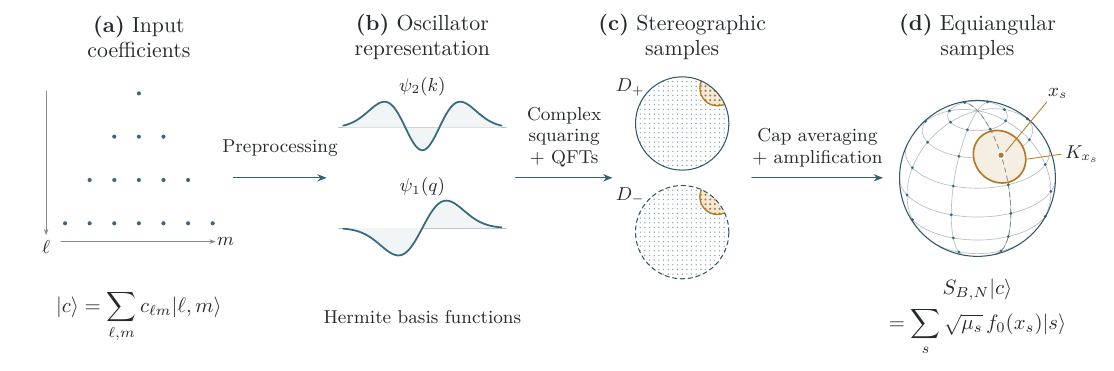}
    \caption[Overview of the quantum spherical harmonic transform]{
    \textbf{Overview of the quantum spherical harmonic transform.}
    Our goal is to convert the harmonic coefficients of
    $f_0=\sum_{\ell,m}c_{\ell m}Y_\ell^m$
    into weighted samples $\sqrt{\mu_s}f_0(x_s)$ at
    equiangular nodes $x_s$.
    \textbf{(a)} To compensate for the final cap averaging,
    preprocessing replaces $c_{\ell m}$ by
    $c_{\ell m}/(2\lambda_\ell)$ on its successful branch.
    Here $\lambda_\ell$ is the degree-$\ell$ multiplier of
    normalized cap averaging; the modified coefficients
    define the wavefunction $f$.
    \textbf{(b)} A Clebsch--Gordan embedding and two quantum
    Hermite transforms represent this corrected input
    in two oscillator coordinates.
    The curves illustrate Hermite basis functions.
    \textbf{(c)} Complex squaring, coherent regridding,
    and two quantum Fourier transforms (QFTs), followed
    by the chart-dependent reflection and spinor
    disentangling, give the stereographic samples.
    The two chart grids extend beyond their respective hemispheres,
    so that a cap crossing the equator fits in one chart.
    \textbf{(d)} The orange regions in panel~(c) illustrate the cap around $x_s$
    across the dashed equator. The circuit evaluates the entire cap
    in one extended chart. A weighted sum of stereographic samples
    approximates the cap average of $f$, which equals
    $f_0(x_s)/2$.
    Incorporating the norm-preserving quadrature
    weights $\mu_s$ gives
    the desired amplitudes up to a common factor.
    Amplitude amplification uses the complete circuit
    and its inverse to remove this factor, producing
    the displayed map up to controlled approximation error.
    Intermediate successful components are not measured
    or renormalized.
    Dots indicate basis addresses or sample positions;
    the grids are schematic and the cap is enlarged
    for visibility.}
    \label{fig:qsht-overview}
\end{figure}

\subsection{Summary of results}
\label{subsec:qsht-results}

\begin{infthm}[Efficient quantum spherical harmonic transform]
\label{thm:intro-qsht}
For every integer $B\geq1$ and $0<\epsilon<1/2$, there is an explicitly computable grid with $\poly(B,1/\epsilon)$ points and a uniform quantum circuit that approximates the sampled spherical harmonic transform~\eqref{eq:intro-qsht} to error at most $\epsilon$, for every normalized input state. The circuit uses
\[
  \poly\!\left(\log B,\log\frac{1}{\epsilon}\right)
  \quad\text{gates and}\quad
  \poly\!\left(\log B,\log\frac{1}{\epsilon}\right)
  \quad\text{qubits},
\]
including workspace, and returns all workspace qubits to their initial state up to the stated error.
\end{infthm}

In particular, the circuit size is polylogarithmic in the input dimension $(B+1)^2$. Reversing the circuit also implements spherical harmonic analysis on the subspace of sampled bandlimited functions, with the same accuracy and cost.

Our starting point is the Jordan--Schwinger description of angular momentum. It identifies $|\ell,m\rangle$ with the occupation labels $|\ell+m,\ell-m\rangle$ of two harmonic oscillators. The QHT efficiently converts these labels into Hermite wavefunctions. The remaining task is to turn those wavefunctions into spherical harmonics.

The Herglotz generating identity makes this connection explicit, but it also exposes the main difficulty. The direct Gaussian map from oscillator states to spherical harmonics has a normalization factor that depends on $\ell$. Implementing that map as a separate nonunitary step would require $\Theta(\sqrt B)$ amplitude amplification in the worst case. Our key idea is to add one qubit and first apply a sparse isometry. This turns the degree-dependent normalization into a factor that cancels the Jacobian of a later change of coordinates. What remains is a sequence of two QHTs, ordinary quantum Fourier transforms, and reversible coordinate changes, all of polylogarithmic cost. The next section explains the construction, and the later sections prove its accuracy on finite grids.

The QSHT lets us work in whichever basis makes a spherical problem simpler. For example, the spherical Laplacian is diagonal in the angular momentum basis, while a position-dependent potential is diagonal in a sampled position basis. The transform therefore gives a useful component for quantum algorithms on the sphere. It does not by itself prove a speedup for a problem whose input or output is an explicit array of all $(B+1)^2$ coefficients. Such a claim also requires accounting for state preparation and measurement.

\paragraph{Example: a rigid rotor.}
Consider a linear rigid rotor, such as a diatomic molecule with fixed bond length, free to rotate in three dimensions. Let $I$ be its moment of inertia. In units where $\hbar=1$, the Hamiltonian is $H_{\mathrm{rot}}=-\Delta_{S^2}/(2I)$, where $\Delta_{S^2}$ is the Laplace–Beltrami operator on the unit sphere. Since $-\Delta_{S^2}Y_\ell^m=\ell(\ell+1)Y_\ell^m$, its evolution is diagonal in the spherical harmonic basis:
\[
  \ket{\ell,m}\longmapsto
  e^{-it\ell(\ell+1)/(2I)}\ket{\ell,m}.
\]
Suppose we are given a bandlimited rotor wavefunction as quantum amplitudes over sampled orientations. We can evolve it for time $t$ by applying the inverse QSHT, computing the above phases from the angular momentum labels, and applying the QSHT again. For a fixed, efficiently computable $t/I$, this uses $\poly(\log B,\log(1/\epsilon))$ gates and qubits to achieve error $\epsilon$.

\paragraph{Application: many-particle states and dynamics.}
QSHT allows us to efficiently prepare correlated many-particle
states on the sphere, including the \emph{harmonic ensemble}, a
rotationally invariant distribution of repelling fermions
\cite{BeltranMarzoOrtega2016}.
We prepare the corresponding Slater determinant by antisymmetrizing
the labels of all spherical harmonics through a chosen degree and
applying QSHT to each particle register. Measuring positions then
samples the ensemble up to discretization error.
QSHT also enables simulation of interacting quantum rotors.
Quantum rotor models arise naturally in the $O(3)$ nonlinear sigma
model and have been studied using tensor networks and quantum
simulation
\cite{BruckmannJansenKuehn2019,JhaRingerSiopsisThompson2024}.
We consider $n$ coupled rotors with Hamiltonian
\[
H=T+V
=\frac{1}{2I}\sum_{i=1}^n\mathbf L_i^2
+J\sum_{(i,j)\in E}e^{-q(1-\mathbf u_i\cdot\mathbf u_j)},
\]
where $\mathbf u_i\in S^2$ denotes the orientation of rotor $i$,
$\mathbf L_i^2$ is its squared angular momentum, $I>0$ is its
moment of inertia, $E$ specifies the interacting pairs, and
$q\ge0$ controls the angular width of the interaction.
Let $\Pi_B$ project each rotor onto spherical harmonics of degree
at most $B$, and write $H_B=\Pi_BH\Pi_B$ on this subspace.
The kinetic energy is diagonal in the spherical harmonic basis,
while the interaction is diagonal in orientation, allowing QSHT
to block encode $\Pi_BV\Pi_B$ without an explicit multipole
expansion. Although the truncated kinetic norm grows quadratically
with $B$, its evolution can be fast-forwarded by computing
angular-momentum phases.
Low and Wiebe's interaction-picture algorithm
\cite{LowWiebe2018} exploits this by applying a truncated Dyson
series to the conjugated interaction, whose norm remains at most
$|J||E|$. Its cost therefore scales with the interaction strength,
while the kinetic norm enters only through logarithmic overhead
in time discretization and phase computation.
This gives a candidate algorithm showing that for fixed $n,E,I,J,t$, we can implement $e^{-itH_B}$ to
operator-norm error $\epsilon$ using
$\operatorname{poly}(\log(B),\log(q),\log(1/\epsilon))$
gates, including for sharply localized interactions. We do not check the discretization bounds here.

\paragraph{Concurrent work.}
Prakash et al.~\cite{PSBC26} give a quantum Fourier transform over
$\mathrm{SU}(2)$ and use it to obtain spherical harmonic transforms
on spheres of any dimension. On $S^2$, both constructions have gate
counts that are polylogarithmic in the bandlimit and the inverse error,
but they encode bandlimited functions differently. For $S^2$, their
construction corrects a weighted sampling map to make it an isometry.
Our construction uses a `spinor lift' and two quantum Hermite transforms
to produce weighted point samples on the Driscoll--Healy grid. This
grid is a standard choice for classical spherical harmonic transforms:
it is equally spaced in latitude and longitude, and its quadrature
preserves inner products exactly between bandlimited functions. Thus
our circuit implements the transform on a standard classical grid,
with the quadrature weights absorbed into the amplitudes and no
correction to the sampling map.

\subsection*{AI Use Disclosure}

ChatGPT-5.6 Sol was used to generate underlying algorithmic and proof ideas. The authors then checked the results, simplified arguments, and refined the presentation into the current form.
Other models, including Claude Fable 5.2 and ChatGPT Astra (ranging from 6 - 6.3), were used  to assist in proofreading and writing. The authors take full responsibility for the correctness of the results.

\newcommand{\Rr}{\mathbb{R}}
\newcommand{\UQHT}{U_{\mathrm{QHT}}}
\newcommand{\VCG}{V_{\mathrm{CG}}}
\newcommand{\SecHerglotz}{\Cref{sec:decomp_continuum}}
\newcommand{\SecContinuum}{\Cref{sec:continuum}}
\newcommand{\SecLift}{\Cref{sec:clebsch-gordan}}
\newcommand{\SecAlgorithm}{\Cref{sec:grid-algorithm}}
\newcommand{\SecRegrid}{\Cref{sec:regridding}}
\newcommand{\SecFourier}{\Cref{sec:stereographic-grid}}
\newcommand{\SecSphereGrid}{\Cref{sec:equiangular-grid}}
\newcommand{\SecAmplify}{\Cref{sec:amplification}}

\section{Overview of the proof}\label{sec:overview}

Our goal is to coherently implement the map $\ket{\ell,m}\mapsto Y_\ell^m(\theta,\varphi)$ on a quantum
computer. To obtain a finite problem, we fix a bandlimit $B$ and restrict to degrees
$0\le\ell\le B$, and we discretize the sphere with an equiangular grid. Let $N$ be the smallest
power of two with $N\ge 2B+2$, and let $x_s$ for $s=(j,k)$ with $0\le j,k<N$ be the point
on the sphere $S^2$ with polar angle $\theta_j=\pi j/N$ and azimuthal angle
$\varphi_k=2\pi k/N$. Our target is the linear map
\begin{equation}\label{eq:ov-target}
  S_{B,N}\ket{\ell,m}=\sum_{s}\sqrt{\mu_s}\;Y_\ell^m(x_s)\ket{s},
  \qquad 0\le\ell\le B,\quad -\ell\le m\le\ell ,
\end{equation}
where $\mu_s$ are the quadrature weights of Driscoll and Healy~\cite{DriscollHealy94}. A convenient property of these weights is that they
integrate the product of any two polynomials of degree at most $B$ exactly over the sphere. The
states $S_{B,N}\ket{\ell,m}$ are therefore orthonormal, so $S_{B,N}$ is an exact isometry
despite the discretization. Our main result is a quantum circuit with
$\mathrm{poly}(\log B,\log(1/\epsilon))$ gates that approximates $S_{B,N}$ up to error
$\epsilon$ in operator norm.

\subsection{Jordan--Schwinger and the quantum Hermite transform}\label{sec:ov-osc}
The spherical harmonics of total degree $\ell$ realize the total spin $\ell$ irreducible representation of $\mathsf{SU}(2)$. That is, $\{Y_\ell^m\}_{m}$ is an orthonormal basis for the total spin $\ell$ representation. But there are other realizations and we will exploit that in our quantum algorithm.

In particular, our starting point is the Jordan--Schwinger model which uses two coupled oscillators to realize irreducible representations of $\mathsf{SU}(2)$~\cite{jordan1935zusammenhang,schwinger1952angular}. The angular momentum labels $(\ell,m)$ correspond to the occupation numbers of two harmonic oscillators:
\[
  \ket{\ell,m}\ \longleftrightarrow\ \ket{n_1,n_2}=\ket{\ell+m,\ \ell-m}.
\]
Each oscillator can be mapped back and forth between an ocuppation number state $\ket{n}$ and its wavefunction, the Hermite function $\psi_n$, using the quantum Hermite transform (QHT)~\cite{hermite2025}. This identification is natural, since the states of two oscillators with total occupation
$n_1+n_2=2\ell$ span a space of dimension $2\ell+1$, and this space transforms under
rotations in the same way as the spherical harmonics of degree $\ell$. The relabeling
itself is simply reversible arithmetic. Applying a QHT to each oscillator then prepares the
product of Hermite functions $\psi_{n_1}(k)\,\psi_{n_2}(q)$, which is a function on the plane $\Rr^2$ with
coordinates $(k,q)$. The question is how to turn this planar function on the plane into the
spherical harmonics $Y_\ell^m$ on the sphere.

That oscillators are a useful starting point can be seen from generating functions. The
Hermite functions are generated by a Gaussian: for a formal variable $z$,
\[
  \sum_{n\ge0}\psi_n(x)\,\frac{z^n}{\sqrt{n!}}
  =\pi^{-1/4}\exp\bigl(-\tfrac12x^2+\sqrt2\,zx-\tfrac12z^2\bigr).
\]

Using one variable for each oscillator, we see that the monomial
associated with the state $\ket{\ell,m}$ is
\[
  p_{\ell,m}(z)=\frac{z_1^{\ell+m}z_2^{\ell-m}}{\sqrt{(\ell+m)!\,(\ell-m)!}},
  \qquad z=(z_1,z_2)^{\mathsf T}.
\]
The same monomials appear in the classic Herglotz identity for spherical
harmonics. For $x\in S^2$,
\begin{equation}
  \mathcal K(z,x):=
  \sum_{\ell=0}^{\infty}\sum_{m=-\ell}^{\ell}
    \sqrt{\frac{4\pi}{2\ell+1}}\,Y_\ell^m(x)\,p_{\ell m}(z)
  =e^{A(z)\cdot x},
  \label{eq:qsht-overview-scalar}
\end{equation}
where
\[
  A(z)=\left(\frac{z_2^2-z_1^2}{2},
             -\frac{i}{2}(z_1^2+z_2^2),z_1z_2\right).
\]
Both generating functions are exponentials of quadratic polynomials.
This suggests looking for a Gaussian integral that takes one to the
other. Comparing coefficients would then give the action of the integral
on every basis state at once.

But there is a catch. The coefficient of $p_{\ell m}$ in
\eqref{eq:qsht-overview-scalar} is proportional to
$Y_\ell^m/\sqrt{2\ell+1}$. Thus the relative amplitudes of different
degrees would change. Over the range $0\leq\ell\leq B$, the largest and
smallest of these factors differ by $\sqrt{2B+1}$. Directly preparing this would require large overheads to amplify these small amplitudes.

\paragraph{Fixing the normalization via spin-weighted harmonics}
To see how to obtain the missing factor, choose a local spin frame
$g_x\in\mathrm{SU}(2)$ taking the north pole to $x$. We fix this choice and suppress it in the arguments of the spin-weighted
harmonics \cite{Boyle_2016}, writing
\[
  {}_sY_j^m(x)
  :=\sqrt{\frac{2j+1}{4\pi}}\,
    \langle j,s|U^{(j)}(g_x)^\dagger|j,m\rangle .
\]
Here $U^{(j)}$ is the spin-$j$ representation of $\mathsf{SU}(2)$. The ordinary spherical
harmonics correspond to $s=0$. We will specify the frame in Section~\ref{sec:qsht-overview-oscillators}. These are a generalization of the spherical harmonics which are properly defined as functions on $\mathsf{SU}(2)$. All of these families have generating function identities quite similar to the classical Herglotz identity. Remarkably, in the case of $s=1/2$ the spurious dimensional factors completely vanish!

Write $z'=g_x^\dagger z$ for $g\in\mathsf{SU}(2)$ and $z = (z_1,z_2)^\top$. In these variables $A(z)\cdot x=z'_1z'_2$,
so the scalar generating function is simply $e^{z'_1z'_2}$. That is,
\begin{align}
    \sum_{\ell=0}^{\infty}\sum_{m=-\ell}^{\ell}
    \sqrt{\frac{4\pi}{2\ell+1}}\,Y_\ell^m(x)\,p_{\ell m}(z) & = \sum_\ell \frac{(z_1')^\ell (z_2')^\ell}{\ell!}\ .
\end{align}
In the rotated variables $z'$, the right hand side is a sum over equal occupations $\ket{\ell,0} \leftrightarrow \ket{\ell,\ell}$ in the Schwinger model. To obtain
spin weight $1/2$, we need the first occupation number to exceed the
second by one. We can achieve this by multiplying by $z'_1$. In terms of the Schwinger model, this is $\ket{j,1/2}\leftrightarrow \ket{j+1/2,j-1/2}$. Notice that $j\pm1/2$ is an integer and hence this is well-defined in the occupation basis of the two oscillators.

This extra power also gives us exactly the normalization we need.
Indeed, in the expansion
\[
  \frac{z'_1}{\sqrt{2\pi}}e^{z'_1z'_2}
  =\frac{1}{\sqrt{2\pi}}\sum_{r=0}^{\infty}
    \frac{(z'_1)^{r+1}(z'_2)^r}{r!},
\]
the coefficient of the normalized monomial $p_{j,1/2}(z')$ for
$j=r+1/2$ is
\[
  \frac{\sqrt{(r+1)!\,r!}}{\sqrt{2\pi}\,r!}
  =\sqrt{\frac{2j+1}{4\pi}}.
\]
To express this series in the original variables, we use
\[
  p_{j,1/2}(g_x^\dagger z)
  =\sum_{m=-j}^{j}
    \langle j,1/2|U^{(j)}(g_x)^\dagger|j,m\rangle\,p_{jm}(z).
\]
We thus obtain the spin-weight-$1/2$ Herglotz identity
(Lemma~\ref{lem:spin_herglotz}),
\begin{equation}
  \mathcal K_{1/2}(z,x):=
  \sum_{j\in\frac12+\mathbb N_0}\sum_{m=-j}^{j}
    {}_{1/2}Y_j^m(x)\,p_{jm}(z)
  =\frac{z'_1}{\sqrt{2\pi}}\,e^{A(z)\cdot x}.
  \label{eq:qsht-overview-spin}
\end{equation}
The coefficient of each normalized monomial is now the desired
spin-weighted harmonic with no additional factor depending on $j$.

We will therefore first implement the transform
\begin{equation}
  |j,m\rangle\longleftrightarrow |j+m,j-m\rangle
  \longmapsto {}_{1/2}Y_j^m(x),
  \qquad j=1/2,3/2,\ldots .
  \label{eq:qsht-overview-odd}
\end{equation}
Its inputs have odd total occupation $2j$, whereas the original inputs
have even total occupation $2\ell$. The next two subsections explain
how a change of coordinates supplies the factor $z'_1$ and how a single
qubit lets us use this odd-occupation transform for ordinary spherical
harmonics.

\subsection{From two oscillators to the sphere}
\label{sec:qsht-overview-oscillators}

We work in the stereographic chart $x_+$. For $t=(u,v)\in\mathbb R^2$,
write
\[
  x(t)=x_+(t)=\frac{(1-|t|^2,\,2u,\,2v)}{\Delta},
  \qquad \Delta=1+|t|^2,\qquad J(t)=\frac{2}{\Delta}.
\]
The area element is $dS=J(t)^2\,d^2t$, so the normalized wavefunction
we seek on the plane is $J(t)\,{}_{1/2}Y_j^m(x(t))$. We use the frame
of Section~4.2.1, whose first column is
\[
  g_{x(t)}|0\rangle =
  \begin{pmatrix}\alpha_+(t)\\ \beta_+(t)\end{pmatrix}
  =\frac{1}{\sqrt{2\Delta}}
    \begin{pmatrix}u+i(1+v)\\ -u+i(1-v)\end{pmatrix}.
\]
The linear factor in \eqref{eq:qsht-overview-spin} is therefore
\[
  L_t(z):=z'_1
  =\overline{\alpha_+(t)}\,z_1+\overline{\beta_+(t)}\,z_2 .
\]
We will obtain the exponential and the linear factor in
\eqref{eq:qsht-overview-spin} from the zeroth and first moments of
the same Gaussian.

\paragraph{The exponential.}
We describe the first oscillator in momentum space and the second in
position space. Since the Fourier transform acts on $\psi_n$ by the
phase $(-i)^n$, it suffices to apply $P=(-i)^{\hat N_1}$ before the two
QHTs. With $y=(k,q)$ the resulting wavefunction is
\[
  f_{jm}(y)=(-i)^{j+m}\psi_{j+m}(k)\psi_{j-m}(q).
\]
It is odd under $y\mapsto-y$ for half-integer $j$ and even for integer
$j$. Combining the two Hermite generating functions, including the
phase $P$, gives
\[
  \mathcal Z(z;y)=\frac{1}{\sqrt\pi}
  \exp\left(-\frac{k^2+q^2}{2}-i\sqrt2\,z_1 k
       +\sqrt2\,z_2 q+\frac{z_1^2-z_2^2}{2}\right).
\]
The coefficient of $p_{jm}(z)$ in $\mathcal Z$ is $f_{jm}(y)$.

A Fourier transform in $y$ would simply return Hermite functions up
to phases. The quadratic dependence of $A(z)$ on $z$ suggests a Fourier
phase that is quadratic in $y$. To this end we introduce the squared
coordinate
\[
  \zeta=k+iq,\qquad
  w=\Phi(y)=\left(\frac{q^2-k^2}{2},-kq\right),
  \qquad w_1+iw_2=-\frac{\zeta^2}{2}.
\]
The $y$-dependent part of the exponent in
$e^{-it\cdot\Phi(y)}\mathcal Z(z;y)$ is
$-\tfrac12 y^{\mathsf T}C_t y+b^{\mathsf T}y$, where
\[
  C_t=\begin{pmatrix}1-iu&-iv\\-iv&1+iu\end{pmatrix},
  \qquad b=\sqrt2\,(-iz_1,z_2)^{\mathsf T}.
\]
We have $\det C_t=\Delta$ and
$\tfrac12 b^{\mathsf T}C_t^{-1}b+\tfrac12(z_1^2-z_2^2)=A(z)\cdot x(t)$.
Completing the square gives
\[
  I_0(z,t):=\int_{\mathbb R^2}e^{-it\cdot\Phi(y)}\mathcal Z(z;y)\,d^2y
  =\frac{2\sqrt\pi}{\sqrt\Delta}\,e^{A(z)\cdot x(t)}.
\]
Comparing coefficients with \eqref{eq:qsht-overview-scalar} yields
the scalar identity
\begin{equation}
  \int_{\mathbb R^2} e^{-it\cdot\Phi(y)} f_{\ell m}(y)\,d^2y
  =\frac{4\pi}{\sqrt{(2\ell+1)\Delta}}\,Y_\ell^m(x(t)).
  \label{eq:qsht-overview-scalar-integral}
\end{equation}
For the odd oscillator states the integral vanishes by parity.
To obtain a nonzero answer we need an odd factor in the integrand.

\paragraph{The linear factor.}
Such a factor arises when we implement complex squaring on
wavefunctions. The map $\Phi$ identifies $y$ and $-y$ and has Jacobian
determinant $|\zeta|^2$. For an odd wavefunction $h$, set
\begin{equation}
  (U_\Phi h)(\Phi(y))=\frac{\sqrt2}{\zeta}\,h(y)
  \qquad (y\ne 0).
  \label{eq:qsht-overview-square}
\end{equation}
The quotient takes the same value at the two preimages. The squared
modulus of the multiplier cancels the Jacobian, with the factor of two
accounting for the two preimages. Thus $\|U_\Phi h\|_2=\|h\|_2$.
Applying the unitary two-dimensional Fourier transform $F$ and
changing variables back to $y$ gives
\begin{equation}
  (F U_\Phi h)(t)=\frac{1}{2\pi\sqrt2}
  \int_{\mathbb R^2}\overline\zeta\,e^{-it\cdot\Phi(y)}h(y)\,d^2y .
  \label{eq:qsht-overview-kernel}
\end{equation}

Norm preservation fixes the magnitude of the multiplier in
\eqref{eq:qsht-overview-square}. We chose its phase so that the
integrand in \eqref{eq:qsht-overview-kernel} contains the linear
polynomial $\overline\zeta=k-iq$. Its effect on our Gaussian is
particularly simple. Differentiating the Gaussian integral with
respect to $b$ shows that inserting $y$ multiplies the integral by
$C_t^{-1}b$. Inserting $k-iq$ therefore multiplies $I_0(z,t)$ by
\[
  (1,-i)C_t^{-1}b
  =\frac{\sqrt2}{\Delta}
    \bigl[(u-i(1+v))z_1-(u+i(1-v))z_2\bigr]
  =\frac{2}{\sqrt\Delta}\,L_t(z).
\]
This is precisely the linear form we were looking for. Only the odd
part of $\mathcal Z$ contributes, and the constants combine to give
\[
  \frac{1}{2\pi\sqrt2}\int_{\mathbb R^2}
    \overline\zeta\,e^{-it\cdot\Phi(y)}\mathcal Z(z;y)\,d^2y
  =\frac{2}{\Delta}\frac{L_t(z)}{\sqrt{2\pi}}e^{A(z)\cdot x(t)}
  =J(t)\mathcal K_{1/2}(z,x(t)).
\]
Comparing coefficients in \eqref{eq:qsht-overview-spin} now yields
\[
  (F U_\Phi f_{jm})(t)=J(t)\,{}_{1/2}Y_j^m(x(t)).
\]
Thus the same operation works for every odd occupation number.
We next show how to use it on an arbitrary superposition of the
even occupation states with which we started.

\subsection{Spherical Harmonics from Spin Weighted Harmonics}\label{sec:ov-lift}
So far we have discussed how to prepare spin-weight $1/2$ spherical harmonics. But, of course, we are really after spherical harmonics themselves. Let $E_x::\ket{j,m}\rightarrow {}_{1/2}Y_j^m(x)$ denote the evaluation map for spin-weight $1/2$ harmonics. In Section~\ref{sec:continuum}, we will show that there exists an isometry
\begin{align}
    V_{CG}^{(\ell)}\ket{\ell,m} \in \mathcal{B}(\mathbb{C}^2)\otimes \mathcal{F}_{odd}\ ,
\end{align}
where $\mathcal{F}_{odd}$ is the odd total occupation space of the two oscillators and further this isometry satisfies
\begin{align}
    (\id \otimes E_x)V_{CG}^{(\ell)}\ket{\ell,m} & = g_x\ket{1} Y_\ell^m(x)\ ,
\end{align}
where $g_x \in \mathsf{SU}(2)$ is known and $g_x\ket{1}$ is the standard action of $\mathsf{SU}(2)$ on a qubit. That is, we can prepare spherical harmonics by first performing $V_{CG}^{(\ell)}$ followed by the spin-weight $1/2$ transform!

This isometry, as the label suggests, is constructed from Clebsch-Gordon rules. Clebsch-Gordon rules allow us to carry spin $\ell$ into spins $\ell\pm 1/2$ by coupling with an additional qubit. Further, this transformation is group equivariant, which is why $g_x\ket{1}$ appears on the right hand side above. Then, knowing the position $x$, we can apply $g_x^\dagger$ to the ancilla and completely disentangle it, recovering the spherical harmonics. At the same time, Clebsch-Gordon rules let us alter the spin-weight as well. Let $S_{1/2}$ denote the spin-weight $1/2$ transform. Informally, we show that
\begin{align}
    S\ket{\ell,m} & = D
    S_{1/2}V_{CG}^{(\ell)}\ket{\ell,m}\ ,
\end{align}
where $D$ disentangles the ancilla qubit through
\begin{align}
    D & = \int_{S^2} g_x^{-1}\otimes \ket{x}\ket{x} dx\ .
\end{align}

\section{Preliminaries}
\paragraph{Notation.} 
We write $\mathbb{N}=\{0,1,2,\ldots\}$.
$\overline{z}$ denotes complex conjugation of a variable $z$, $A^\dagger$ the adjoint of an operator $A$, $\id$ (or $I$) the identity, and $\mathbf{1}_{S}$ the indicator of a set or condition $S$. We identify $(k,q)\in\mathbb{R}^2$ with $k+iq\in\mathbb{C}$ when convenient, and for $t,w\in\mathbb{R}^2$ we write $t\cdot w$ for the Euclidean inner product. The partial derivative with respect to a variable $x$ is denoted $\partial_x$, and $\nabla$ denotes the gradient.

For a function $f$, $\norm{f}$ denotes the $L^2$ norm, which we also write $\norm{\cdot}_2$. We write $\norm{\cdot}_1$ and $\norm{\cdot}_\infty$ for the $L^1$ and supremum norms, $\norm{f}_{C^1}=\norm{f}_\infty+\norm{\nabla f}_\infty$, and $\norm{\cdot}_{\rm op}$ for the operator norm. For a function with values in $\mathbb{C}^2$, all of these norms are taken with the Euclidean norm on $\mathbb{C}^2$; for instance,
\begin{equation}
    \norm{G}^2=\sum_{i\in\{0,1\}}\int_{\mathbb{R}^2}\abs{G_i(y)}^2\,d^2y .
\end{equation}

We say a function $f: \mathbb{R}^n \to \mathbb{C}^n$ is \emph{Scwhartz} if for every multi-index $\alpha,\beta \in \mathbb{N}^n$,
\begin{equation}
    \sup_{y \in \mathbb{R}^n} \abs{y_1^{\alpha_1}y_2^{\alpha_2} \ldots y_n^{\alpha_n} \cdot \partial_{y_1}^{\beta_1} \partial_{y_1}^{\beta_1} \ldots \partial_{y_1}^{\beta_1} \, f(y_1,\ldots,y_n)} < \infty
\end{equation}

\subsection{Spherical harmonics}
In this section, we formally define the spherical harmonic functions and state useful properties. Spherical harmonic functions are composed of two main parts: associated Legendre polynomials and an exponential term.

The Legendre polynomials $P_\ell$ are classical orthogonal polynomials defined over the domain $[-1,1]$. They arise as the solutions to Legendre's equation
\begin{equation}\label{eq:legendre-equation}
(1-x^2)P_\ell^{\prime \prime}(x) - 2x P_\ell^\prime(x) + \ell(\ell + 1)P_\ell(x),
\end{equation}
but are also often defined implicitly via the Rodrigues formula:
\begin{equation}\label{eq:rodrigues-formula}
    P_\ell(x) = \frac{1}{2^\ell \ell!} \frac{\rd^\ell}{\rd x^\ell}(x^2-1)^\ell.
\end{equation}
For each $\ell \in \N$ there are $2 \ell + 1$ associated Legendre polynomials. In particular, for $m \in \{-\ell,\ldots,0,\ldots,\ell\}$, the associated Legendre polynomial $P_\ell^{(m)}(x)$ is defined as
\begin{equation}
    P_\ell^{(m)}(x) = (-1)^m(1-x^2)^{m/2}\frac{\rd^m}{\rd x^m} P_\ell(x)
\end{equation}
if $m \geq 0$ and
\begin{equation}
    P_\ell^{(m)}(x) = (-1)^m \frac{(\ell + m)!}{(\ell - m)!}P_{\ell}^{(-m)}(x)
\end{equation}
if $m < 0$.

Using the associated Legendre polynomials, the spherical harmonics are readily defined in polar coordinates. Concretely, for $\ell \in \N$ and for an integer $m$ such that $-\ell \leq m \leq \ell$, we define the spherical Harmonic $Y_\ell^{(m)}$ as
\begin{equation}\label{eq:polar-spherical-harmonics}
    Y_{\ell,m}(\theta, \varphi) = \sqrt{\frac{2\ell + 1}{4 \pi} \cdot \frac{(\ell-m)!}{(\ell + m)!}} P_{\ell}^{(m)}(\cos \theta)e^{\ri m \varphi}.
\end{equation}

\subsection{Representation Theory of $\SUt$}
The finite dimensional continuous representations of $\SUt$ can be labeled with a parameter $j\in \mathbb{N}/2 = \{0,1/2,1,3/2,\ldots\}$. To each $j$ is associated a representation $V_j$ which we call the total spin $j$ irrep. Each $V_j$ has dimension $2j+1$ and a basis labeled by $\ket{\ell,m}$ where $m\in \{-j,\ldots, j\}$. To define the action of $\SUt$ on these spaces, we consider the Lie algebra $\mathfrak{su}(2) = \langle iJ_X,iJ_Y,iJ_Z \rangle $. This is completely determined by the action of $J_Z$ and $J_\pm$, where $J_\pm = J_X \pm i J_Y$. Then, the defining expressions are
\begin{align}
    J_Z \ket{j,m} & = m\ket{j,m},\\
    J_+ \ket{j,m} & = \sqrt{(j-m)(j+m+1)}\ket{j,m+1},\\
    J_- \ket{j,m} & = \sqrt{(j+m)(j-m+1)}\ket{j,m-1},
\end{align}
where $J_+\ket{j,j} =0$ and $J_- \ket{j,-j} = 0$. For irrep $V_j$, we will let $U^{(j)}$ denote the corresponding unitary representation $U^{(j)}(g) \in \mathcal{U}(V_j)$.

\subsection{$\SUt$ and the Hopf Fibration}
Unit vectors in $\mathbb{C}^2$ can be mapped to points on the sphere via the Hopf map. A vector $z = (z_1, z_2)^\top$ can be represented by
\begin{align}
    z \mapsto (x_i = z^\dagger \sigma_i z)_i\ ,
\end{align}
where $\sigma_i$ is the corresponding Pauli matrix. The north pole is then mapped to by $(1,0)^\top$ as well as all vectors of the form $e^{i\theta Z} (1,0)^\top$. We can generalize this and map each element $g\in \mathsf{SU}(2)$ to an element of the sphere via
\begin{align}
    \eta ::g \mapsto \left(x_i = (1,0) g^\dagger \sigma_i g \begin{pmatrix}
        1 \\ 0
    \end{pmatrix}\right)_{i}\ .
\end{align}
The map $\eta$ is the celebrated Hopf fibration $\eta: \SUt\cong S^3 \rightarrow S^2$. This is not a bijection and, in particular, the pre-image of each $x\in S^2$ is homeomorphic to $S^1 \cong \mathsf{U}(1)$. To complete this to a local diffeomorphism, we also choose a right-handed oriented frame for the tangent space at this point on the sphere. The frame can be fully specified by a single unit tangent vector. One such choice is the map
\begin{align}
    \alpha :: g \mapsto \frac{1}{2}\left(x_i = (1,1) g^\dagger \sigma_i g \begin{pmatrix}
        1 \\ 1
    \end{pmatrix}\right)_{i}\ .
\end{align}
One can verify that this is indeed in the tangent space of $\eta(g)$. Right-handedness of the frame then uniquely identifies another unit vector in the tangent space as the remaining basis element. For our purposes, however, it is not necessary to explicit obtain this vector. In summary, the map $g \mapsto (\alpha(g),\eta(g))$ is a local diffeomorphism ($\pm g$ have the same image and hence this is a double cover) from $\mathsf{SU}(2)$ to the unit tangent space $UTS^2$

We will repeatedly need an inverse to $\eta$ which maps $S^2$ to $\SUt$. We call such a map a section. By the Hairy Ball Theorem, a section cannot be continuous on the entire sphere and instead we will have to define sections on charts. See Section~\ref{sec:spin-weight_eval} for our specific choice of sections.

\subsection{Spin-Weighted-Spherical Harmonics}\label{sec:spin_weight}
Consider waves radiating from a source region. We may want to study their distribution at some fixed, probably large, radius from the source. There are two relevant quantities: the amplitude and the polarization at each point on the sphere of the desired radius. This could be encoded as the magnitude and phase of a complex number. However, polarization requires a reference frame. In particular, a specific frame of the tangent space to the sphere at each point. Hence, such waves need to be described by functions on points on the sphere as well as a local frame. These are best described as functions $f: \mathsf{Spin}(3) \cong \mathsf{SU}(2)\rightarrow \mathbb{C}$~\cite{Boyle_2016}. If we focus on $L^2(\mathsf{SU}(2))$, we arrive at a generalization of the spherical harmonics, the so-called \textit{spin-weighted spherical harmonics}. 

These can be constructed using a technique similar to the Wigner D-matrix formulation. Let 
\begin{align}
    V_j := \text{span}(\{\ket{\j,m} \ \vert \ m \in \{-j,\ldots,j\}\})
\end{align}
be the spin $j$ representation of $\mathsf{SU}(2)$. Then, we can define the spin-weighted spherical harmonics as
\begin{align}
    {}_s Y_j^m(g) & = \sqrt{\frac{2j+1}{4\pi}}\langle j,s\vert U^{(j)}(g)^\dagger \vert j,m\rangle \ .
\end{align}
Notice that $s=0$ recovers the standard Spherical Harmonics. These are orthogonal functions on $\SUt$, as one can verify using
\begin{align}
    \int_{\SUt} U^{(j)}(g) \ketbra{j,s}{j,s}U^{(j)}(g)^\dagger d\mu(g) & = \frac{1}{2j+1}\id_{V_j}\ .
\end{align}
We include the factor of $\sqrt{4\pi}$ so that these functions are normalized when acting on the sphere. That is, given a choice of sections and hence an assignment $g(x)\in \SUt$ for all $x\in S^2$, we have 
\begin{align}
    \int_{S^2} \overline{{}_s Y_{j'}^m(g(x))}{}_sY_j^m(g(x) dS(x) & = \delta_{j,j'}\delta_{m,m'}\ .
\end{align}
Note that this identity is independent of the choice of frame.

Fixing $j$, $\text{span}\{{}_sY_{j}^{-j},\ldots {}_s Y_j^j\}$ is isomorphic to $V_j$ as a representation of $\SUt$. This can be verified directly from the definition:
\begin{align}
    (h{}_s Y_j^m)(g) & = {}_s Y_j^m(h^{-1}g) \\
    & = \sqrt{\frac{2j+1}{4\pi}}\langle j,s \vert U^{(j)}(g)^\dagger U^{(j)}(h)\ket{j,m}\\
    & = \sum_{m'} [U^{(j)}(h)]_{m',m} {}_s Y_j^{m'}(g)\ .
\end{align}

Unlike the standard spherical harmonics, they pick up phases when applying a $Z$ rotation on the right:
\begin{align}
    {}_s Y_j^m(g e^{-i\theta Z/2}) & = e^{is\theta} {}_s Y_j^m(g)\ .
\end{align}
This corresponds to a $Z$ rotation changing the orientation of the tangent space at the North pole.

\subsection{Continuous-variable quantum information}

A quantum state is represented by a normalized $L^2$-integrable function $\psi(x)$:
\begin{equation}
    \int_{\R} \psi^*(x) \psi(x) \ \rd x = 1.
\end{equation}

Two commonly encountered operators are the position operator $\position$ and momentum operator $\momentum$:
\begin{equation}\label{eq:position-momentum-operators}
    (\position \psi)(x) = x \cdot \psi(x),\quad (\momentum \psi)(x) = -\ri \frac{\rd}{\rd x} \psi(x).
\end{equation}
We can also define the continuous-variable Fourier transform:
\begin{equation}\label{eq:continous-qft}
    (\fourier f)(x) = \frac{1}{\sqrt{2\pi}}\int_{-\infty}^{\infty} f(w) e^{-\ri w x}\ \rd w.
\end{equation}

A well-known fact is the duality of the position and momentum operators under the continuous-variable fourier transform:
\begin{equation}\label{eq:posiiton-momentum-fourier-duality}
    \position \fourier = \fourier \momentum = -\ri \fourier \frac{\rd}{\rd x} , \quad \fourier \position = - \momentum \fourier = \ri \frac{\rd}{\rd x} \fourier
\end{equation}
A useful identity is the anti-Hermiticity of the derivative operator:
\begin{equation}
    \left(\frac{\rd}{\rd x}\right)^\dagger = -\frac{\rd}{\rd x}.
\end{equation}
This can be easily shown. Indeed, for any $L^2$-integrable $\psi, \phi$, we can integrate by parts:
\begin{align}
    \left\langle \frac{\rd}{\rd x} \psi,  \phi\right\rangle &= \int_{\R} \left(\frac{\rd}{\rd x} \psi(x)\right)^* \phi(x)\ \rd x \\
    &= \left(\lim_{x \to \infty} \psi^*(x)\phi(x) - \lim_{x \to -\infty} \psi^*(x)\phi(x)\right)- \int_{\R}\psi^*(x) \left(\frac{\rd}{\rd x} \phi(x)\right)\ \rd x \\
    &= - \int_{\R}\psi^*(x) \left(\frac{\rd}{\rd x} \phi(x)\right)\ \rd x \\
    &= \left\langle \psi, - \frac{\rd}{\rd x}  \phi\right\rangle.
\end{align}

\subsection{Bosons and Fock spaces}

An alternative representation of continuous-variable quantum systems comes in the form of bosons and Fock spaces.
Fock basis states of $m$-mode bosonic systems are the number states $\ket{n_1,\ldots,n_m}$. This vector specifies the occupation number $n_i$ of (i.e. number of bosons in) each mode $i$. Operators in Fock space are generated by the algebra of the raising and lowering operators $a_i^\dagger, a_i$. The raising and lowering operators act on the number states as follows:
\[
a_i\ket{n_1,\ldots, n_i,\ldots,n_m} = \sqrt{n_i}\ket{n_1,\ldots, n_i-1,\ldots,n_m}
\]
\[
a_i^\dagger\ket{n_1,\ldots, n_i,\ldots,n_m} = \sqrt{n_i+1}\ket{n_1,\ldots, n_i+1,\ldots,n_m}
\]
The raising and lowering operators obey the bosonic canonical commutation relations:
\begin{equation}\label{eq:bosonic-ccrs}
    [a_i, a_j] = 0,\quad [a_i, a_j^\dagger] = \delta_{i,j}.
\end{equation}
The number operator $i$, which extracts the occupation number of mode $i$, is given by $\hat N_i = a_i^\dagger a_i$. 

For a two-mode system, we define the $\mathfrak{su}(2)$ generators
\begin{equation}\label{eq:su-2-generators}
    J_z = \frac{\hat N_1 - \hat N_2}{2},\quad J_{+} = a_1^\dagger a_2,\quad J_{-} = a_2^{\dagger}
\end{equation}
These operators can easily be seen to satisfy the angular momentum relations:
\begin{equation}\label{eq:su-2-angular-momentum-relations}
    [J_z, J_{+}] = J_+,\quad [J_z, J_{-}] = J_-, \quad [J_+, J_{-}] = 2 J_z.
\end{equation}

The raising and lowering operators can also be used to define the quadrature operators:
\begin{equation}\label{eq:quadrature}
    q_i = \frac{a_i + a_i^\dagger}{\sqrt{2}},\ p_i = \frac{a_i - a_i^\dagger}{\ri\sqrt{2}}.
\end{equation}
In some literature, the $q_i$ are referred to as the \say{position} quadratures and the $p_i$ are referred to as the \say{momentum} quadratures. A straightforward computation reveals that
\begin{equation}\label{eq:quadrature-squared-number-relation}
    q_i^2 + p_i^2 = \hat{N}_i + 1.
\end{equation}

\subsection{Clebsch-Gordan}\label{sec:CG}
Let $V_{j}$ and $V_{\ell}$ be the spin $j$ and $\ell$ irreducible representations of $\mathsf{SU}(2)$. Then, $V_{j} \otimes V_{\ell}$ is a representation with the group action $U^{(j)}(g)\otimes U^{(\ell)}(g)$. However, this larger representation may no longer be irreducible. Taking $j=1/2$, a single qubit, the Clebsch-Gordan rules for $\mathsf{SU}(2)$ tell us that
\begin{align}
    V_{1/2} \otimes V_\ell \cong V_{\ell + 1/2}\oplus V_{\ell-1/2}\ .
\end{align}
Further, the Clebsch-Gordan rules explicitly yield the states realizing the decomposition on the right hand side (which are unique up to phases):
\begin{align}
    \ket{\ell+1/2, m} & = \sqrt{\frac{\ell+m+1/2}{2\ell+1}} \ket{0}\ket{\ell,m-1/2} + \sqrt{\frac{\ell-m+1/2}{2\ell+1}} \ket{1}\ket{\ell,m+1/2}, \\
    \ket{\ell-1/2, m} & = \sqrt{\frac{\ell-m+1/2}{2\ell+1}} \ket{0}\ket{\ell,m-1/2} - \sqrt{\frac{\ell+m+1/2}{2\ell+1}} \ket{1}\ket{\ell,m+1/2}.
\end{align}
Now, take odd Fock space $\mathcal{F}_{odd}$. It follows that
\begin{align}
    V_{1/2}\otimes \mathcal{F}_{odd} \cong V_0 \oplus_{\ell \in \mathbb{N}_+} V_\ell \otimes \mathbb{C}^2\ .
\end{align}
We can specify a basis for the right hand side by selecting the total spin of the second tensor factor and then the basis state from the Clebsch-Gordan rules we just gave. We define
\begin{align}
    T_+^{(\ell)} & := \ket{0} a_2^\dagger - \ket{1}a_1^\dagger, \\
    T_-^{(\ell)} & := \ket{0} a_1 + \ket{1}a_2\ .
\end{align}
Using the Clebsch-Gordan rules, one can verify that
\begin{align}
    T_+ \ket{\ell,m} & = \sqrt{2\ell+2}\ket{\ell+1/2;\ell,m},\\
     T_- \ket{\ell,m} & = \sqrt{2\ell}\ket{\ell-1/2;\ell,m},\\
\end{align}
where we are using a coupled basis $\{\ket{\ell\pm 1/2; \ell, m}\}_{\ell,m}$ where the second two numbers label the total spin and z-component of the two coupled oscillators and the first labels the total spin of the original oscillator, which corresponds to a multiplicity label in the isotypic decomposition of $\mathcal{H}$. We can also define normalized versions:
\begin{align}
    C_+^{(\ell)}:= \frac{1}{\sqrt{2\ell+2}}T_+,\quad C_-^{(\ell)} := \frac{1}{\sqrt{2\ell}}T_-\ .
\end{align}
By construction, these satisfy
\begin{align}
    C_\pm^{(\ell)} U^{\ell}(g) \ket{\ell,m} & = g\otimes U^{\ell\pm1/2}(g) C_\pm^{(\ell)} \ket{\ell,m}\ .
\end{align}
That is, $C^{(\ell)}_\pm$ is an equivariant isometry from $V_\ell$ into $V_{1/2}\otimes \mathcal{F}_{odd}$. The sign $\pm$ corresponds to if we are mapping $V_\ell$ into $V_{1/2}\otimes V_{\ell+1/2}$ or $V_{1/2}\otimes V_{\ell - 1/2}$.

\subsection{Bargmann space}
The Bargmann space formalism is a useful mapping from $m$-mode Fock space to the space of holomorphic functions on $m$ complex variables. Formally, a Bargmann space is the space of holomorphic functions $f: \C^n \to \C$ satisfying
\begin{equation}
    \norm{f}^2 = \pi^{-m} \int_{\C^m} \abs{f(z)}^2 \cdot e^{-\abs{z}^2}\ \rd z < \infty.
\end{equation}

The vacuum state is associated in Bargmann space with the function $f(z) = 1$. We also make the following associations for raising and lowering operators:
\begin{equation}\label{eq:bargmann-raising-lowering-defs}
    a_i^\dagger \to z_i, \quad a_i = \frac{\partial}{\partial z_i}.
\end{equation}
The mapping between the Fock and Bargmann space representations is unitary. That is, if $\ket{\psi}$ and $\ket{\phi}$ are $m$-mode states that are represented in Bargmann space by holomorphic functions $f_\psi$ and $f_\phi$, respectively, then
\[
\langle\phi|\psi\rangle = \pi^{-m}\int_{\C^m} f_\phi(z)^* f_\psi(z) \cdot e^{-\abs{z}^2} \ \rd z
\]

We additionally have the desirable property that a Fock state $\ket{n_1,\ldots, n_m}$ is associated with a monomial in Bargmann space:
\begin{equation}
    \frac{z_1^{n_1} z_2^{n_2}\ldots z_n^{n_m}}{\sqrt{n_1!n_2!\ldots n_m!}}.
\end{equation}

Thus, by expanding any holomorphic function as a multinomial series (which is guaranteed to converge by holomorphism), one can convert from the Bargmann representation to the corresponding Fock state.

\subsection{Stereographic Projection}\label{sec:setero}
We will make usage of the stereographic projection of the sphere. This is a diffeomorphism from the sphere (minus one point) to $\mathbb{R}^2$. In Section~\ref{sec:continuum} we will use the following two stereographic projects, with exceptional points $(\pm1,0,0)$.
\begin{align}
    t_+(x) = (u,v) & = \left(\frac{x_2}{1+x_1}, \frac{x_2}{1+x_1}\right), \\
    t_-(x) = (u.v) & = \left(\frac{x_2}{1-x_1}, \frac{x_2}{1-x_1}\right)\ .
\end{align}
It is not hard to see that $t_+$ ($t_-$) is well-defined whenever $x_1 \neq -1$ ($1$) and the image of both maps is all of $\mathbb{R}^2$. While the maps are discontinuous at a pole, they are an isomorphism for $L^2(S^2)$:
\begin{align}
    \Vert f \Vert^2 & = \int_{S^2} \vert f(x)\vert^2 dS(x)  = \int_{\mathbb{R}^2} \vert f(x_\pm(t))\vert^2 \frac{4}{(1+\vert t\vert^2)^2}d^2t,\ \forall f \in L^2(S^2)\ ,
\end{align}
where $4/(1+\vert t\vert^2)^2$ is the Jacobian for the change of variables and $x_\pm(t)$ is the inverse of the projection.

To obtain smooth maps on the entire sphere, we can split into charts 
\begin{align}
    \left\{ (U_+, t_+), (U_-, t_-) \right\}, \quad U_\pm = \{x\in S^1 \ \vert \ \text{sgn}(x_1) = \pm1\} \ .
\end{align}
Then, the image $t_\pm(U_\pm)=D = \{ (u,v) \ \vert \ u^2 + v^2 \leq 1\}$ of both projections is the unit disk. This gives us the $L^2(S^2)$ isomorphism
\begin{align}
    \int_{S^2} \vert f(x)\vert^2 dS(x) & = \int_{D} \vert f(x_+(t))\vert^2 \frac{4}{(1+\vert t\vert^2)^2}d^2t + \int_{D} \vert f(x_-(t))\vert^2 \frac{4}{(1+\vert t\vert^2)^2}d^2t\ .
\end{align}

\subsection{The harmonic oscillator and Hermite transform}
One of the most fundamental hamiltonians in all of physics is the quantum harmonic oscillator (QHO):
\begin{equation}\label{eq:qho}
    -\frac{1}{2}\frac{\rd^2}{\rd x^2} + \frac{1}{2}x^2.
\end{equation}

The eigenstates of the QHO are the Hermite functions $\psi_k(x) = H_k(x)e^{-x^2/2}$, where $H_k$ are the Hermite polynomials:
\begin{equation}\label{eq:hermite-polynomials}
    H_k(x) = (-1)^ne^{\frac{x^2}{2}}\frac{\rd^n}{\rd x^n} e^{-\frac{x^2}{2}}.
\end{equation}

An easy consequence of the position-momentum fourier duality in equation \eqref{eq:posiiton-momentum-fourier-duality} is that the Hermite functions are eigenfunctions of the continuous-variable fourier transform:
\begin{equation}\label{eq:hermite-continuous-fourier-eigenstates}
    \fourier\psi_n(x) = \ri^n \psi_n(x).
\end{equation}

The Hermite functions additionally satisfy the following three-term recurrence relations:
\begin{equation}\label{eq:hermite-recurrence-x}
    x \psi_n(x) = \sqrt{\frac{n}{2}} \psi_{n-1}(x) + \sqrt{\frac{n+1}{2}}\psi_{n+1}(x)
\end{equation}
\begin{equation}\label{eq:hermite-recurrence-derivative}
    \frac{\rd}{\rd x} \psi_n(x) = \sqrt{\frac{n}{2}} \psi_{n-1}(x) - \sqrt{\frac{n+1}{2}}\psi_{n+1}(x)
\end{equation}
We define a continuum Hermite transform to be the unitary map
\begin{equation}
    \qht \ket{n} = \psi_n(x).
\end{equation}

A discrete quantum Hermite transform was recently shown to be efficiently implementable \cite{hermite2025}.

\section{Continuum Factorization}\label{sec:continuum}
This section proves the continuum identity (\cref{thm:continuum-identity}). We first derive it in the
language of spin-weighted harmonics, which explains where the lift comes from. In
\cref{sec:oscillator-identity} we give a second, self-contained proof in oscillator
variables, which is the one sketched in \cref{sec:ov-lift}.

\subsection{Spherical Harmonics from Spin-Weighted Harmonics}
We would like to implement a transform for the standard spherical harmonics. Using Clebsch-Gordan rules, we will show that this can be obtained by instead performing a spin-$1/2$ weighted spherical harmonic transform. Let $E_g$ denote the evaluation map with action 
\begin{align}
    E_g\ket{j,m} & = {}_{1/2}Y_j^m(g),\ j \in \mathbb{N}+\frac{1}{2},\ g\in \SUt\ .
\end{align}
Recall that $V_{1/2}\otimes \mathcal{F}_{odd}$, as a representation of $\SUt$ decomposes into $V_0$ and two copies of $V_\ell$ for every positive $\ell \in \mathbb{N}$. In Section~\ref{sec:CG} we presented a basis realizing this decomposition and showed that there are isometric intertwiners $C_\pm^{(\ell)}$ that take $\ket{\ell,m}$ to a normalized state in each copy of $V_\ell$ respectively. Hence, every equivariant embedding of $\mathcal{F}_{even}$ into $V_{1/2}\otimes \mathcal{F}_{odd}$ is some combination of these two intertwiners with weights that may be functions of the total spin $\ell$. We will now show that coupling changes the spin-weight as well and can be used to recover the spherical harmonics from the spin-$1/2$ weighted harmonics.

\begin{lemma}\label{lem:spin_weight_down}
    Let $E_g$ be the spin-weight-$1/2$ harmonic evaluation map for $g\in \SUt$ and $C_\pm^{(\ell)}$ the Clebsch-Gordan intertwiners for spin $\ell$. Then,
    \begin{align}
        (\id \otimes E_g) V_{CG}^{(\ell)}\ket{\ell,m} & = g\ket{1} Y_\ell^m(\eta(g))\ ,
    \end{align}
    where $V_{CG}^{(\ell)}$ is an isometry defined as
    \begin{align}
        V_{CG}^{(\ell)} = \left(\sqrt{\frac{\ell}{2\ell+1}}C_-^{(\ell)} - \sqrt{\frac{\ell+1}{2\ell+1}}C_+^{(\ell)}\right), \ \ell > 0\ .
    \end{align}
    For $\ell = 0$, $V_{CG}^{(0)} = -C_+^{(0)}$.
\end{lemma}
\begin{proof}
    Recall that evaluation for spin-weighted harmonics is, by definition,
    \begin{align}
        E_g & = \sum_{j \in \mathbb{N}+1/2}\sqrt{\frac{2j+1}{4\pi}}\langle j,1/2\vert U^{(j)}(g)^\dagger \ .
    \end{align}
    So, we have that
    \begin{align}
        (\id \otimes E_g) C_+^{(\ell)}\ket{\ell,m} & = \sqrt{\frac{2\ell+2}{4\pi}}(\id \otimes \langle \ell + 1/2, 1/2\vert U^{(\ell+1/2)}(g)^\dagger) C_+^{(\ell)} \ket{\ell,m}\\
        & = \sqrt{\frac{2\ell+2}{4\pi}} (g \otimes \langle \ell + 1/2, 1/2\vert) C_+^{(\ell)} U^{(\ell)}(g)^\dagger\ket{\ell,m}\ ,
    \end{align}
    where the equality follows from the equivariance of the Clebsch-Gordan intertwiner. Expanding $C_+^{(\ell)}$, we obtain
    \begin{align}
    (\id \otimes \langle \ell+1/2,1/2\vert) C_+^{(\ell)} & = \sqrt{\frac{\ell}{2\ell+2}}\ket{0}\bra{\ell,1} - \sqrt{\frac{\ell+1}{2\ell+2}} \ket{1}\bra{\ell,0}\ .
    \end{align}
    And thus,
    \begin{align}
        (\id \otimes E_g) C_+^{(\ell)}\ket{\ell,m} & = \sqrt{\frac{\ell}{4\pi}} g\ket{0} \langle \ell, 1 \vert U^{(\ell)}(g)^\dagger \vert \ell ,m\rangle  - \sqrt{\frac{\ell+1}{4\pi}} g\ket{1} \langle \ell, 0 \vert U^{(\ell)}(g)^\dagger \vert \ell ,m\rangle\\
        & = \sqrt{\frac{\ell}{2\ell+1}}g\ket{0} {}_1Y^m_\ell(g) - \sqrt{\frac{\ell+1}{2\ell+1}}g\ket{1} Y_\ell^m(g)\ ,
    \end{align}
    where we are using the definition of the spin weighted harmonics. Via similar steps, we obtain
    \begin{align}
          (\id \otimes E_g) C_-^{(\ell)} \ket{\ell,m} & = \sqrt{\frac{\ell+1}{2\ell+1}}g\ket{0} {}_1Y^m_\ell(g) + \sqrt{\frac{\ell}{2\ell+1}}g\ket{1} Y_\ell^m(g)\ .
    \end{align}
    Taking the linear combination $\sqrt{\frac{\ell}{2\ell+1}}C_-^{(\ell)} - \sqrt{\frac{\ell+1}{2\ell+1}}C_+^{(\ell)}$ cancels the spin-weight-one terms and leaves only the spherical harmonics as desired.

    Lastly, $V_{CG}^{(\ell)}$ is clearly an isometry since it is a normalized linear combination of isometries with orthogonal images.

    In the special case of $\ell = 0$, the intertwiner $C_-^{(0)}$ does not exist. Instead, there is only 
    \begin{align}
        C^{(0)}_+ \ket{0,0} & = \frac{1}{\sqrt{2}}\ket{0}\ket{1/2,-1/2} - \frac{1}{\sqrt{2}}\ket{1}\ket{1/2,1/2}\ .
    \end{align}
    The calculations above show that
    \begin{align}
        (\id \otimes E_G) C_+^{(0)}\ket{0,0} & = -g\ket{1} Y_0^0(g)\ .
    \end{align}
    Hence, $-C_+^{(0)}$ is the isometry we seek.
\end{proof}

Given a section, we can map spin-weight-$1/2$ harmonics to functions on the sphere. Fixing such a choice of sections $g(x)\in \SUt$ we can define
\begin{align}
    E: \mathcal{F}_{odd}\rightarrow L^2(S^2) :: (E\ket{j,m})(x) = {}_{1/2}Y_j^m(g(x)).
\end{align}
Lemma~\ref{lem:spin_weight_down} tells us that applying $E$ to $V_{CG}^{(\ell)}\ket{\ell,m}$ produces a function on the sphere that encodes the desired spherical harmonic tensored with a rotation of the ancilla qubit. However, knowing $g(x)$, we can define a disentangling/decoding map
\begin{align}
    D = \int_{S^2} g(x)^{-1}\otimes \ketbra{x}{x} dS(x)\ .
\end{align}

\begin{corollary}
    Given sections $g(x)$ with associated evaluation and decoding maps $E$ and $D$. Then,
    \begin{align}
        D(\id\otimes E)V_{CG}^{(\ell)}\ket{\ell,m} & = \ket{1}\otimes \int_{S^2}Y_\ell^m(x) \ket{x} dS(x)\ . 
    \end{align}
\end{corollary}
\begin{proof}
    The evaluation map can be rewritten as
    \begin{align}
        E & = \int_{S^2} \ket{x}E_{g(x)} dS(x)\ .
    \end{align}
    Then, Lemma~\ref{lem:spin_weight_down} implies that
    \begin{align}
        (\id \otimes E)V_{CG}^{(\ell)}\ket{\ell,m} & = \int_{S^2} g(x)\ket{1} \otimes Y_{\ell}^m(x) \ket{x} dS(x)\ .
    \end{align}
    Applying $D$ removes the rotation on the ancilla and completes the proof.
\end{proof}

\subsection{Spin-weight-$1/2$ Harmonic Evaluation}\label{sec:spin-weight_eval}
\subsubsection{Choice of Sections}
It will be easiest to describe our sections in terms of stereographic coordinates. Recall from Section~\ref{sec:setero} the two stereographic projections
\begin{align}
    t_+(x) & = \left(\frac{x_2}{1+x_1}, \frac{x_3}{1+x_1} \right),\\
    t_-(x) & = \left(\frac{x_2}{1-x_1}, \frac{x_3}{1-x_1} \right).
\end{align}
The general form of a section is
\begin{align}
    g(x) & = \begin{pmatrix}
        \alpha(x) & -\overline{\beta(x)} \ \\
        \beta(x) & \overline{\alpha(x)}
    \end{pmatrix}\ .\label{eq:eta}\ ,
\end{align}
with $\vert \alpha(x)\vert^2 + \vert \beta(x)\vert^2 = 1$. In stereographic coordinates, we will choose
\begin{align}\label{eq:sections}
    \alpha_+(t)  = \frac{u+i(1+v)}{\sqrt{2(1+\vert t\vert^2)}}, \quad & \beta_+(t)  = \frac{-u+i(1-v)}{\sqrt{2(1+\vert t\vert^2)}}\\
    \alpha_{-}(t)   = \frac{1+v+iu}{\sqrt{2(1+\vert t\vert^2)}}, \quad &\beta_{-}(t)  = \frac{v-1+iu}{\sqrt{2(1+\vert t\vert^2)}}\ .
\end{align}
We will denote the corresponding element of $\SUt$ by $g_\pm(t)$. Restricted to $U_\pm$, the numerators and denominators for the matrix entries are bounded, which improves numerical stability. These two frames are related by
\begin{align}
    g_-(u,v) & = -iZ g_+(-u,v)\ .
\end{align}

\subsubsection{Decomposition of the Evaluation Map}\label{sec:decomp_continuum}
We will continue by deriving a decomposition of the evaluation map $E$ into a series of isometries and unitaries. Instead of working directly on the sphere, as we did in defining this evaluation map, we will instead work in stereographic coordinates. Splitting into the two inverse maps $g_\pm(t)$, we will derive expressions for two evaluation maps
\begin{align}
    \mathcal{E}_+: \mathcal{F}_{odd}\rightarrow L^2(\mathbb{R}^2),\quad \mathcal{E}_-: \mathcal{F}_{odd}\rightarrow L^2(\mathbb{R}^2)
\end{align}
such that
\begin{align}
    (\mathcal{E}_\pm \ket{\ell,m}) (t) = \frac{2}{\Delta} {}_{1/2}Y_\ell^m(g_\pm(t))\ .
\end{align}
Notice that this is the desired spin-$1/2$ harmonic up to the square root of the Jacobian. Hence, both $\mathcal{E}_+$ and $\mathcal{E}_-$ are isometries. Here the output domain is $\mathbb{R}^2$ and not the unit disk $D$. We will return to this later.

In our expansion we will require one additional change of coordinates. Define the map
\begin{align}
    \Phi(k,q) = \left(\frac{q^2-k^2}{2}, -kq\right)\ .
\end{align}
    
We will let $w=(w_1,w_2) = \Phi(k,q)$ for convenience. 

\begin{proposition}
We collect some facts about the operator $\Phi$.
\begin{enumerate}[label=(\arabic*)]
    \item $\abs{\Phi(k,q)} = \frac{\abs{t}^2}{2}$.
    \item $\Phi$ is a two-to-one mapping. In particular, $\Phi(-k,-q) = \Phi(k,q)$.
    \item Let $\nabla \Phi$ be the Jacobian of $\Phi$. $\abs{\det\nabla \Phi(k,q)} = k^2+q^2$.
\end{enumerate}
\end{proposition}

\begin{proof}
We begin by observing that
\begin{equation}
w_1 + \ri w_2 = \frac{q^2-k^2}{2} - \ri kq = \frac{q^2 - 2\ri kq - k^2}{2} = \frac{\left(q - \ri k\right)^2}{2}.
\end{equation}
From this, (1) is immediate. We can also easily see that $\Phi$ is a two-to-one mapping, as both $(k,q)$ and $(-k,-q)$ map to the same image, but $w$ determines $(k,q)$ exactly up to global sign.

To show (3) we compute the Jacobian exactly:
\[
\nabla \Phi = \begin{pmatrix}
    -k & q \\ -q & -k
\end{pmatrix}.
\]
The determinant of this is $k^2 + q^2$, and so (3) follows.
\end{proof}

Since $\Phi$ is two-to-one and even, we can associate each image $w = \Phi(k,q)$ with a choice $t = (k,q)$ where $k \geq 0$.
Consider the mapping $U_\Phi$ from the space of $L^2$-integrable odd functions to the space of $L^2$-integrable functions defined as
\begin{equation}
    (U_\Phi g)(w) = \frac{\sqrt{2}(k - \ri q)}{k^2+q^2} g(k,q),
\end{equation}
where $w = \Phi(k,q)$.

Since $g$ and $k - \ri q$ are odd, and $\Phi^{-1}(w) = \{(k,q), (-k,-q)\}$, this mapping is well-defined. We show that this mapping is an isometry:

\begin{proposition}\label{prop:UPhi-isometry}
    $U_\Phi$ is an isometry from the space of $L^2$-integrable odd functions into the space of $L^2$-integrable functions. In particular, for any $L^2$-integrable odd $h$,
    \[
    \norm{U_{\Phi}h} = \norm{h}
    \]
\end{proposition}
\begin{proof}
    We will replace the integral over $w$ with an integral over $u,v$. Since $\Phi$ is two-to-one, this double-counts all possible $w = \Phi(u,v)$ and thus the replacement integral incurs a factor of $\frac{1}{2}$.
    \begin{align}
        \norm{U_{\Phi}h}^2 = \int_{\Phi(\R^2)} \abs{(U_{\Phi}h)(w)}^2 \ \rd w &= \frac{1}{2} \int_{\R^2} \abs{\frac{\sqrt{2}(k - \ri q)}{k^2 + q^2}h(k,q)}^2 (k^2+q^2) \ \rd k \rd q \\
        &= \frac{1}{2} \int_{\R^2} \frac{2 \abs{k - \ri q}^2}{k^2+q^2} \cdot \abs{h(k,q)}^2 \ \rd k \rd q \\
        &= \int_{\R^2} \abs{h(k,q)}^2 \ \rd k \rd q = \norm{h}^2. \qedhere
    \end{align}
\end{proof}
Now, $U_{QHT}^{\otimes 2}\ket{\ell,m}$ is, under the Schwinger representation, the product $\psi_{\ell+m}(q_1)\psi_{\ell-m}(q_2)$ is an odd function of $(q_1,q_2)$ since $\psi_n(-q) = (-1)^n \psi_n(q)$. Hence, we can apply $U_\phi$ to the product without issue. 

\begin{theorem}\label{thm:spin_transform}
    For the choices of sections in Eq~\eqref{eq:eta}, the stereographic coordinate evaluations maps $\mathcal{E}_\pm$ decompose into a product of unitaries and isometries as follows:
    \begin{align}
        \mathcal{E}_+ = \mathcal{F}^{\otimes 2} U_\Phi U_{QHT}^{\otimes 2}P_1,\quad \mathcal{E}_- = R_u \mathcal{F}^{\otimes 2} U_\Phi U_{QHT}^{\otimes 2}P_2\ ,
    \end{align}
    where $\mathcal{F}$ is the one-dimensional Fourier transform, $P_1 \ket{\ell,m} = (-i)^{\ell+m}\ket{\ell,m}$, $P_2\ket{\ell,m} = (-i)^{\ell-m}\ket{\ell,m}$, and $(R_u g)(u,v) = g(-u,v)$ is a reflection across the $v$-axis.
\end{theorem}
To prove this theorem, we first introduce a spin-$1/2$ weighted harmonic version of the classical Herglotz identity~\cite{NIST:DLMF}.

\begin{lemma}\label{lem:spin_herglotz}
    Let $g \in \mathsf{SU}(2)$ and consider the change of coordinates
    \begin{align}
        \begin{pmatrix}
            z_1'\\
            z_2'
        \end{pmatrix} & = g^\dagger \begin{pmatrix}
            z_1 \\
            z_2
        \end{pmatrix}\ .
    \end{align}
    Then, it holds that
    \begin{align}
        \frac{z_1'}{\sqrt{2\pi}}e^{z_1' z_2'} & = \sum_{j \in \mathbb{N} + 1/2} \sum_{m=-j,\ldots,j} {}_{1/2}Y_j^m(g) \frac{z_1^{j+m} z_2^{j-m}}{\sqrt{(j+m)!(j-m)!}}\ .
    \end{align}
\end{lemma}
\begin{proof}
    By construction of the spin-weight-$1/2$ harmonics, evaluation at $g=\id$ is given by
    \begin{align}
        \bra{\Omega_{\id}} = \sum_{j\in \mathbb{N}+1/2} \sqrt{\frac{2j+1}{4\pi}}\bra{j,1/2}\ .
    \end{align}
    If we realize the number states in the Schwinger model, this is
    \begin{align}
         \bra{\Omega_{\id}}_{Sch} & = \sum_{k=0}^\infty \sqrt{\frac{k+1}{2\pi}} \bra{k+1, k}\\
         & = \frac{1}{\sqrt{2\pi}}\sum_{k=0}^\infty  \bra{k,k} a_1\\
         & = \bra{0,0}e^{a_1 a_2} \frac{a_1}{\sqrt{2\pi}}\ .
    \end{align}
    Applying the dual of the Bargmann transform, this becomes the integral kernel
    \begin{align}
        \frac{z_1}{\sqrt{2\pi}}e^{z_1 z_2}\ ,
    \end{align}
    as we would expect. Evaluation at other elements of $\mathsf{SU}(2)$ is then given by
    \begin{align}
        \bra{\Omega_{g}}_{Sch} & =  \bra{\Omega_{\id}}_{Sch} g^\dagger\\
        & = \bra{0,0}e^{a_1 a_2} \frac{a_1}{\sqrt{2\pi}} g^\dagger\\
        & = \bra{0,0}g^\dagger e^{g a_1 g^\dagger ga_2 g^\dagger}\frac{g a_1 g^\dagger}{\sqrt{2\pi}}\\
        & = \bra{0,0}e^{a_1' a_2'}\frac{a_1'}{\sqrt{2\pi}}\ ,
    \end{align}
    where we are using that the annihilation operators $a_1$ and $a_2$ evolve under conjugation by $g\in \SUt$ as
    \begin{align}
        \begin{pmatrix}
            a_1'\\
            a_2 '
        \end{pmatrix} & =  g^\dagger \begin{pmatrix}
            a_1 \\
            a_2
        \end{pmatrix}\ ,
    \end{align}
    where we view $g$ as a 2 by 2 matrix in the final expression above. Again applying the dual Bargmann transform, this becomes the integral kernel
    \begin{align}
        \frac{z_1'}{\sqrt{2\pi}}e^{z_1' z_2'}\ .
    \end{align}
    The evaluation functional, by definition, can also be written as
    \begin{align}
        \bra{\Omega_g} & = \sum_{j \in \mathbb{N} + 1/2}\sum_m {}_{1/2}Y_{j}^m(g) \bra{\ell,m}\ .
    \end{align}
    Performing the Bargmann transform on this completes the proof.
\end{proof}
\begin{corollary}\label{cor:herglotz}
    Given a choice of sections
    \begin{align}
        g(x) & = \begin{pmatrix}
            \alpha_x & -\overline{\beta_x}\\
            \beta_x & \overline{\alpha_x}\ .
        \end{pmatrix}
    \end{align}
    Then,
    \begin{align}
        \frac{\overline{\alpha}_x z_1 + \overline{\beta}_x z_2}{\sqrt{2\pi}}e^{A(z) \cdot x} & = \sum_{\ell \in \mathbb{N}+1/2}\sum_m {}_{1/2}Y_\ell^m(x) \frac{z_1^{\ell+m} z_2^{\ell-m}}{\sqrt{(\ell+m)!(\ell-m)!}}\ , \label{eq:spin_herglotz}
    \end{align}
    where
    \begin{align}
        A(z) \equiv (\frac{-z_1^2 + z_2^2}{2}, -i\frac{z_1^2+z_2^2}{2}, z_1z_2)\ .
    \end{align}
\end{corollary}
\begin{proof}
    We must have that $\eta \circ g(x) = x$. This implies that
    \begin{align}
        x_1 + i x_2 & = 2\overline{\alpha_x} \beta_x\ , \\
        x_3 & = \vert \alpha_x\vert^2 - \vert \beta_x \vert^2\ .
    \end{align}
    Using these rules to simplify the exponent from the spin-weight $1/2$ Herglotz identity completes the proof.
\end{proof}

We will apply the inverse Bargmann transform in two different ways to Eq.~\eqref{eq:spin_herglotz}. The first is simply inverting to first quantization to obtain
\begin{align}
    \mathcal{B}^{-1}\otimes \mathcal{B}^{-1} \left[ \frac{\overline{\alpha}_x z_1 + \overline{\beta}_x z_2}{\sqrt{2\pi}}e^{A(z) \cdot x}\right] & = \sum_{j \in \mathbb{N}+1/2} \sum_m {}_{1/2}Y_j^m(x)\psi_{j+m} \psi_{j-m}\ .
\end{align}

We will now compute the Bargmann inverse in a second way.

\begin{lemma}\label{lem:bargmann_inv_second}
For a fixed unit vector $x\in S^2$ with $x_2 \neq 0$, it holds that
    \begin{align}\mathcal{B}^{-1}\otimes\mathcal{B}^{-1}[e^{A(z)\cdot x}](q_1,q_2) & = \frac{e^{i\mathrm{sgn}(x_2) \pi/4}}{\sqrt{2\pi \vert x_2\vert}} \exp\left[ -\frac{i}{2x_2}\left((1+ x_1)q_1^2 - 2x_3 q_1q_2+(1-x_1)q_2^2\right)\right]\ .
    \end{align}
\end{lemma}
\begin{proof}
    First, realize that 
    \begin{align}
        A(z) \cdot x & = \frac{1}{2} z^\top W(x) z\ ,
    \end{align}
    where $z = (z_1,z_2)$ and 
    \begin{align}
        W(x) & = \begin{pmatrix}
            -x_1 - ix_2 & x_3 \\
            x_3 & x_1 - ix_2
        \end{pmatrix}
         .
    \end{align}
    Let us assume that the inverse Bargmann transformation of the generator takes the form
    \begin{align}
        f(q_1,q_2) & = c(x) \exp\left[\frac{i}{2} q^\top C(x) q\right]\ ,
    \end{align}
    where $q=(q_1,q_2)$ and $C$ is a real-valued symmetric matrix. The Bargmann transform of this ansatz is
    \begin{align}
        \mathcal{B}\otimes \mathcal{B}[f](z) & = \frac{c(x)}{\sqrt{\pi}}\int_{\mathbb{R}^2} \exp\left[ -\frac{\vert q\vert^2}{2}-\frac{z\cdot z}{2} + \sqrt{2}z \cdot q +\frac{i}{2}q^\top C(x) q\right]dq_1 dq_2\\
        & = \frac{c(x)}{\sqrt{\pi}}e^{-z\cdot z/2}\int_{\mathbb{R}^2}\exp\left[-\frac{1}{2}q^\top(\mathbb{I}-iC(x))q +\sqrt{2}z\cdot q \right] dq_1 dq_2\\   
        & = c(x)\frac{2\sqrt{\pi}}{\sqrt{\det(\mathbb{I}-iC(x))}} \exp\left[z^\top(\mathbb{I}-iC(x))^{-1}z - \frac{z\cdot z}{2} \right]\\
        & = c(x)\frac{2\sqrt{\pi}}{\sqrt{\det(\mathbb{I}-iC(x))}} \exp\left[ \frac{1}{2}z^\top(\mathbb{I}+iC(x))(\mathbb{I}-iC(x))^{-1}z\right]\ ,
    \end{align}
    where the first line is the definition of the Bargmann transform, the third follows from evaluating the Gaussian integral, and the fourth from
    \begin{align}
        2(\mathbb{I}-iC(x))^{-1} -\mathbb{I} & = \left(2\mathbb{I}-(\mathbb{I}-iC(x)) (\mathbb{I} - iC(x))\right)^{-1}\\
        & = (\mathbb{I} + iC(x))(\mathbb{I}-iC(x))^{-1}\ .
    \end{align}
    We now choose $C(x)$ such that $(\id+iC(x))(\id-iC(x))^{-1}=W(x)$. This is exactly the Cayley transform of the skew-Hermitian matrix $iC(x)$ and has solution
    \begin{align}
        C(x) & := i(\id - W(x))(W(x)+\id)^{-1}\ .
    \end{align}
    To complete the proof, we take
    \begin{align}
        c(x) & : =\frac{\sqrt{\det (\id - iC(x))}}{2\sqrt{\pi}}
    \end{align}
\end{proof}

We can now prove Theorem~\ref{thm:spin_transform} by switching to Stereographic coordinates.
\begin{proof}[Proof of Theorem~\ref{thm:spin_transform}]
    Note that multiplication by $z$ in Bargmann space becomes the operator
    \begin{align}
        \mathcal{B}^{-1}M_z \mathcal{B} = \frac{1}{\sqrt{2}}\left( q - \partial_q\right)\ ,
    \end{align}
    where $M_z$ is the operator for multiplication by $z$. Then, combining Corollary~\ref{cor:herglotz} and Lemma~\ref{lem:bargmann_inv_second}, we know that
    \begin{align}
        \sum_{j \in \mathbb{N}+1/2} \sum_m {}_{1/2}Y_j^m(g(x))\psi_{j+m}(q_1) \psi_{j-m}(q_2) & = \frac{1}{2\sqrt{\pi}}\left(\overline{\alpha_x}(q_1-\partial_{q_1}) +  \overline{\beta_x}(q_2-\partial_{q_2})\right)\frac{e^{i\mathrm{sgn}(x_2) \pi/4}}{\sqrt{2\pi \vert x_2\vert}}* \nonumber\\ & \exp\left[ -\frac{\ri}{2x_2}\left((1+ x_1)q_1^2 - 2x_3 q_1q_2+(1-x_1)q_2^2\right)\right]\ ,\label{eq:bargmann_invs}
    \end{align}
    We now rewrite the right hand side in stereographic coordinates. Define
    \begin{align}
        c(t) & = e^{i \text{sgn}(u)\pi/4}\sqrt{\frac{1+\vert t\vert^2}{4\pi \vert u \vert}}\ .
    \end{align}
    Splitting into the two projections for $x$, the terms after the multiplication by $\overline{\alpha}z_1 + \overline{\beta}z_2$ on the right-hand size of Eq.~\eqref{eq:bargmann_invs} can be written as $K_\pm(t,q_1,q_2)$, where we are defining
    \begin{align}
        K_+ & = c(t) \exp\left[ -\frac{\ri}{2u}((q_1-vq_2)^2 + u^2 q_2^2) \right], \\
        K_- & = c(t) \exp\left[ -\frac{\ri}{2u}((q_2-vq_1)^2 + u^2 q_1^2)\right].
    \end{align}
    We will continue by proving the identity for $K_+$ and then return and show the identity for $K_-$. Recall that
    \begin{align}
        \alpha(t) & = \frac{u+\ri(1+v)}{\sqrt{2(1+\vert t\vert^2)}}, \quad \beta(t)  = \frac{-u+\ri(1-v)}{\sqrt{2(1+\vert t\vert^2)}}\ .
    \end{align}
    Evaluating, we see that
    \begin{align}
         \frac{1}{2\sqrt{\pi}}\left(\overline{\alpha_x}(q_1-\partial_{q_1}) +  \overline{\beta_x}(q_2-\partial_{q_2})\right) K_+(t,q_1,q_2) & = \sqrt{\frac{1+\vert t\vert^2}{8\pi}}\left( \frac{q_1 - vq_2}{u} - \ri q_2 \right)K_+(t,q_1,q_2)\ .
    \end{align}
    Now, we will take the inverse Fourier transform of the first coordinate $q_1$ and use the fact that
    \begin{align}
    \int_{\mathbb{R}}e^{i(-ax^2+bx)}dx & = \sqrt{\frac{\pi}{\vert a\vert}}e^{-i\text{sgn}(a)\pi /4} e^{ib^2/(4a)},\ a\neq 0\ .
\end{align}
    Let $k$ be the Fourier conjugate coordinate for $q_1$. One can confirm that
    \begin{align}
        \partial_{q_1} K_+(t,q_1,q_2) & = -\frac{i}{u}(q_1-vq_2)K_+(t,q_1,q_2)\ .
    \end{align}
    Since $\mathcal{F}^\dagger \partial_q = -ik \mathcal{F}^\dagger$, we obtain
    \begin{align}
        \frac{1+\vert t\vert^2}{4\pi\sqrt{2}}(k-iq)e^{-i(u,v)\cdot \Phi(k,q)} & = (\mathcal{F}^\dagger \otimes \id)\sum_{j \in \mathbb{N}+1/2} \sum_m {}_{1/2}Y_j^m(g_+(t))\psi_{j+m}(q_1) \psi_{j-m}(q) \\
        & = \sum_{j \in \mathbb{N}+1/2}\sum_m i^{j+m}{}_{1/2}Y_j^m(g_+(t)) \psi_{j+m}(k) \psi_{j-m}(q)\ ,
    \end{align}
    where we have used that $\mathcal{F}^\dagger[\psi_n] = i^n\psi_n$. Using the orthnormality of Hermite functions, we obtain
    \begin{align}
        {}_{1/2}Y_j^m(g_+(t)) & = (-i)^{j+m}\frac{\Delta}{4\pi\sqrt{2}}\int_{\mathbb{R}^2} (k-iq_2) e^{-i(u,v)\cdot \Phi(k,q_2)} \psi_{j+m}(k)\psi_{j-m}(q_2) dk dq_2\ .
    \end{align}
    Multiplying both sides by $2/(1+\vert t\vert^2)$, the square root of the Jacobian, we obtain
    \begin{align}
        \frac{2}{1+\vert t\vert^2}{}_{1/2}Y_j^m(g_+(t)) & = (-i)^{j+m}\frac{1}{2\pi\sqrt{2}} \int_{\mathbb{R}^2} (k-iq_2) e^{-i(u,v)\cdot \Phi(k,q_2)} \psi_{j+m}(k)\psi_{j-m}(q_2) dk dq_2\ .
    \end{align}
    We recognize the phase $(-i)^{\ell+m}$ as $P_1$. Next, applying $U_{QHT}^{\otimes 2}$ to $\ket{\ell,m}$ would yield $\psi_{\ell+m}\psi_{\ell-m}$ as above. Since this is an odd function of $k$ and $q_2$, we can apply $U_\Phi$. We have that
    \begin{small}
    \begin{align}
        &\frac{1}{2\pi\sqrt{2}} \int_{\mathbb{R}^2} (k-iq_2) e^{-i(u,v)\cdot \Phi(k,q_2)} \psi_{j+m}(k)\psi_{j-m}(q_2) \rd k \rd q_2 \\ & = \frac{1}{4\pi} \int_{\mathbb{R}^2}  e^{-i(u,v)\cdot \Phi(k,q_2)}\frac{\sqrt{2}(k-iq_2)}{k^2+q^2}(k^2+q^2) \psi_{j+m}(k)\psi_{j-m}(q_2)dkdq_2\\
        & = \frac{1}{2\pi}\int_{\mathbb{R}^2} e^{-i(u,v)\cdot w}(U_\Phi \psi_{j+m}\psi_{j-m})(w) d^2w\\
        & = (\mathcal{F}^{\otimes 2}U_\Phi \psi_{j+m}(k)\psi_{j-m}(q_2))(t)\ ,
    \end{align}
    \end{small}
    where the second equality is using that $k^2+q^2$ is the Jacobian for the change of variables and that $\Phi$ is two-to-one. This completes the proof for $\mathcal{E}_+$. To prove the claim for $\mathcal{E}_-$ we recall that
    \begin{align}
        g_-(u,v) & = -iZ g_+(-u,v)\ .
    \end{align}
    Hence,
    \begin{align}
        (\mathcal{E}_-\ket{j,m})(t) & = \frac{2}{1+\vert t\vert^2}{}_{1/2}Y_j^m(g_-(u,v)) \\
        & = \frac{2}{1+\vert t\vert^2}{}_{1/2}Y_j^m(-iZ g_+(-u,v))\\
        & = \frac{2}{1+\vert t\vert^2}\sqrt{\frac{2j+1}{4\pi}}\langle j, 1/2 \vert U^{(j)}(g_+(-u,v))^\dagger U^{(j)}(e^{i \pi Z/2})\ket{j,m}\\
        & = \frac{2}{1+\vert t\vert^2}e^{i\pi m}{}_{1/2}Y_j^m(g_+(-u,v))\\
        & = e^{i\pi m}(-i)^{j+m}(R_u \mathcal{F}^{\otimes 2} U_\Phi U_{QHT}^{\otimes 2} \ket{\ell,m})(u,v) \ .
    \end{align}
    The phase is $e^{-i\pi(j-m)/2} = (-i)^{j-m}$, which is exactly the action of $P_2$.

    Lemma~\ref{lem:bargmann_inv_second} required $x_2 \neq 0$. In stereographic coordinates, this is the requirement that $u\neq 0$. Since the spin-weight-$1/2$ harmonics are continuous functions and $g_\pm(t)$ is continuous as well, equality everywhere except for $u = 0$ implies equality at $u =0$ as well.
\end{proof}

\subsection{Continuum Identity}
\begin{theorem}\label{thm:continuum-identity}
    Let $\mathcal{E}_\pm$ be the evaluation maps for the two choices of stereographic projection and $\mathcal{D}_\pm$ the corresponding disentangler
    \begin{align}
        \mathcal{D}_\pm & = \int_{\mathbb{R}^2} g_\pm(t)^{-1}\otimes \ketbra{t}{t} d^2t\ .
    \end{align}
    Then, we have that
    \begin{align}
        \mathcal{D}_+(\id \otimes \mathcal{F}^{\otimes 2} U_\Phi U_{QHT}^{\otimes 2}P_1)V_{CG}^{(\ell)}\ket{\ell,m} & = \ket{1} \otimes \int_{\mathbb{R}^2} Y_\ell^m(x_+(t)) \frac{2}{1+\vert t\vert^2}\ket{t}d^2t\ ,\\
        \mathcal{D}_-(\id \otimes R_u \mathcal{F}^{\otimes 2} U_\Phi U_{QHT}^{\otimes 2}P_2)V_{CG}^{(\ell)}\ket{\ell,m} & = \ket{1} \otimes \int_{\mathbb{R}^2} Y_\ell^m(x_-(t)) \frac{2}{1+\vert t\vert^2}\ket{t}d^2t\ .
    \end{align}
    Each component in both maps is an isometry or unitary.
\end{theorem}
\begin{proof}
    From Lemma~\ref{lem:spin_weight_down}, we know that $D_{\pm}(\id\otimes \mathcal{E}_\pm)V_{CG}$ maps number states to spherical harmonics in stereographic coordinates tensor a qubit in the fixed state $\ket{1}$. Then, Theorem~\ref{thm:spin_transform} gives the desired decompositions of $\mathcal{E}_\pm$.
\end{proof}
For numerical stability, we will want to use the two charts $U_\pm$. To that end, introduce an extra qubit and define the combined map
\begin{align}
    \mathcal{E}\ket{j,m} & = \ket{0}P_D\mathcal{E}_+\ket{j,m} + \ket{1}P_D\mathcal{E}_-\ket{j,m}\ ,
\end{align}
where $P_D : L^2(\mathbb{R}^2) \rightarrow L^2(D)$ is the restriction to the unit disk. We can now define a combined decoder
\begin{align}
    \mathcal{D} & = \ketbra{0}{0}\otimes \int_{D} g_+(t)^\dagger \otimes \ketbra{t}{t} dt + \ketbra{1}{1}\otimes \int_{D} g_-(t)^\dagger \otimes \ketbra{t}{t} dt \ .
\end{align}
\begin{corollary}
    Let $J\mathcal{S}\ket{\ell,m}$ denote the two-chart map
    \begin{align}
        J\mathcal{S}\ket{\ell,m} & = \ket{0}\ket{1}\int_{D}Y_\ell^m(x_+(t)) \frac{2}{1+\vert t\vert^2}d^2t + \ket{1}\ket{1}\int_{D}Y_\ell^m(x_-(t)) \frac{2}{1+\vert t\vert^2}d^2t\ .
    \end{align}
    Then,
    \begin{align}
        \frac{J\mathcal{S}}{\sqrt{2}}\ket{\ell,m} & = \mathcal{D}(\id \otimes \id \otimes  P_D)\mathcal{R}\mathcal{K}\mathcal{P}(\id_C\otimes V_{CG})(\ket{+}_C\ket{\ell,m})\ ,
    \end{align}
    where
    \begin{align}
        \mathcal{R} & = \ketbra{0}{0}_C\otimes \id \otimes \id + \ketbra{1}{1} \otimes \id \otimes R_u,\\
        \mathcal{K} & = \id \otimes \mathcal{F}^{\otimes 2}U_\Phi U_{QHT}^{\otimes 2}, \\
        \mathcal{P} & = \ketbra{0}{0}\otimes \id \otimes P_1 + \ketbra{1}{1}\otimes \id \otimes P_2\ .
    \end{align}
\end{corollary}
\subsection{The continuum identity in oscillator variables}\label{sec:oscillator-identity}

This section gives a direct proof of the continuum identity for the chart $x_+$, in the form used in \Cref{sec:ov-lift}. It uses only the classical Herglotz identity and one Gaussian integral, and it does not rely on \cref{lem:bargmann_inv_second}.

Throughout, $t=(u,v)\in\mathbb{R}^2$, $\Delta=1+\abs{t}^2$, $y=(k,q)$, $\zeta=k+iq$ and $d_\ell=2\ell+1$. We write
\begin{align}
    f_{\ell m}(k,q) = (-i)^{\ell+m}\,\psi_{\ell+m}(k)\,\psi_{\ell-m}(q)
\end{align}
for the wavefunction of $\ket{\ell,m}$ in the representation where the first oscillator is described in momentum space, that is, $f_{\ell m} = U_{QHT}^{\otimes 2}P_1\ket{\ell,m}$. We use the classical Herglotz identity~\cite[Section 14.30]{NIST:DLMF}: for $z=(z_1,z_2)\in\mathbb{C}^2$ and $x\in S^2$,
\begin{align}
    e^{A(z)\cdot x} = \sum_{\ell=0}^\infty\sum_{m=-\ell}^{\ell}\sqrt{\frac{4\pi}{2\ell+1}}\,Y_\ell^m(x)\,\frac{z_1^{\ell+m}z_2^{\ell-m}}{\sqrt{(\ell+m)!(\ell-m)!}}\ ,\label{eq:herglotz-scalar}
\end{align}
with $A(z)$ as in \cref{cor:herglotz}. It also follows from the argument that proves \cref{cor:herglotz}: by definition, $\sum_m Y_\ell^m(\eta(g))\bra{\ell,m} = \sqrt{(2\ell+1)/4\pi}\,\bra{\ell,0}U^{(\ell)}(g)^\dagger$, so the left-hand side of~\eqref{eq:herglotz-scalar} is the Bargmann kernel of $\sum_\ell \bra{\ell,0}U^{(\ell)}(g)^\dagger = \bra{0,0}e^{a_1a_2}U(g)^\dagger$, which is $e^{z_1'z_2'} = e^{A(z)\cdot\eta(g)}$.

\begin{lemma}[Gaussian moments]\label{lem:gaussian-moments}
    For all $\ell\geq 0$, $-\ell\leq m\leq\ell$ and $t\in\mathbb{R}^2$,
    \begin{align}
        \int_{\mathbb{R}^2} e^{-it\cdot\Phi(y)}\,f_{\ell m}(y)\,d^2y & = \frac{4\pi}{\sqrt{d_\ell\,\Delta}}\;Y_\ell^m(x_+(t))\ ,\label{eq:moment-zero}\\
        \int_{\mathbb{R}^2} \abs{\zeta}^2\,e^{-it\cdot\Phi(y)}\,f_{\ell m}(y)\,d^2y & = \frac{8\pi\sqrt{d_\ell}}{\Delta^{3/2}}\;Y_\ell^m(x_+(t))\ ,\label{eq:moment-two}\\
        \int_{\mathbb{R}^2} \overline{\zeta}\,e^{-it\cdot\Phi(y)}\,(i\partial_k+\partial_q)f_{\ell m}(y)\,d^2y & = (u-iv)\int_{\mathbb{R}^2} \abs{\zeta}^2\,e^{-it\cdot\Phi(y)}\,f_{\ell m}(y)\,d^2y\ .\label{eq:moment-parts}
    \end{align}
\end{lemma}
\begin{proof}
    By the generating function of the Hermite functions, for $z\in\mathbb{C}^2$,
    \begin{align}
        \mathcal{Z}(z;y) := \sum_{n_1,n_2\geq 0}(-i)^{n_1}\psi_{n_1}(k)\psi_{n_2}(q)\frac{z_1^{n_1}z_2^{n_2}}{\sqrt{n_1!\,n_2!}} = \frac{1}{\sqrt{\pi}}\exp\left[-\frac{k^2+q^2}{2}-i\sqrt{2}z_1k+\sqrt{2}z_2q+\frac{z_1^2-z_2^2}{2}\right]\ .
    \end{align}
    Since $\Vert (1+x^2)\psi_n\Vert_{L^1(\mathbb{R})}$ grows at most polynomially in $n$, the series converges in $L^1(\mathbb{R}^2,(1+\abs{y}^2)d^2y)$, and we may integrate it term by term against $e^{-it\cdot\Phi(y)}$ and against $\abs{\zeta}^2e^{-it\cdot\Phi(y)}$. Using $-it\cdot\Phi(y) = \frac{iu}{2}(k^2-q^2)+ivkq$, we have
    \begin{align}
        e^{-it\cdot\Phi(y)}\mathcal{Z}(z;y) = \frac{e^{(z_1^2-z_2^2)/2}}{\sqrt{\pi}}\exp\left[-\frac{1}{2}y^\top\mathsf{A}y+b^\top y\right],\quad \mathsf{A} = \begin{pmatrix}1-iu & -iv\\ -iv & 1+iu\end{pmatrix},\quad b = \sqrt{2}\begin{pmatrix}-iz_1\\ z_2\end{pmatrix}\ .
    \end{align}
    The real part of $\mathsf{A}$ is the identity, so the following Gaussian integrals converge absolutely:
    \begin{align}
        \int_{\mathbb{R}^2}e^{-\frac12y^\top\mathsf{A}y+b^\top y}d^2y & = \frac{2\pi}{\sqrt{\det\mathsf{A}}}\,e^{\frac12b^\top\mathsf{A}^{-1}b}\ ,\\
        \int_{\mathbb{R}^2}y^\top y\;e^{-\frac12y^\top\mathsf{A}y+b^\top y}d^2y & = \frac{2\pi}{\sqrt{\det\mathsf{A}}}\,e^{\frac12b^\top\mathsf{A}^{-1}b}\left(\tr\mathsf{A}^{-1}+(\mathsf{A}^{-1}b)^\top(\mathsf{A}^{-1}b)\right)\ .
    \end{align}
    We have $\det\mathsf{A}=1+u^2+v^2=\Delta$ and
    \begin{align}
        \mathsf{A}^{-1} = \frac{1}{\Delta}\begin{pmatrix}1+iu & iv\\ iv & 1-iu\end{pmatrix},\qquad \tr\mathsf{A}^{-1} = \frac{2}{\Delta}\ .
    \end{align}
    A direct computation with $x_+(t) = (1-\abs{t}^2,2u,2v)/\Delta$ gives
    \begin{align}
        \frac12b^\top\mathsf{A}^{-1}b+\frac{z_1^2-z_2^2}{2} & = \frac{1}{\Delta}\left(-(1+iu)z_1^2+2vz_1z_2+(1-iu)z_2^2\right)+\frac{z_1^2-z_2^2}{2} = A(z)\cdot x_+(t)\ ,\\
        (\mathsf{A}^{-1}b)^\top(\mathsf{A}^{-1}b) & = \frac{4}{\Delta}\,A(z)\cdot x_+(t)\ .
    \end{align}
    Therefore
    \begin{align}
        \int_{\mathbb{R}^2}e^{-it\cdot\Phi(y)}\mathcal{Z}(z;y)\,d^2y & = \frac{2\sqrt{\pi}}{\sqrt{\Delta}}\,e^{A(z)\cdot x_+(t)}\ ,\label{eq:gen-moment-zero}\\
        \int_{\mathbb{R}^2}\abs{\zeta}^2e^{-it\cdot\Phi(y)}\mathcal{Z}(z;y)\,d^2y & = \frac{4\sqrt{\pi}}{\Delta^{3/2}}\left(1+2A(z)\cdot x_+(t)\right)e^{A(z)\cdot x_+(t)} = \frac{4\sqrt{\pi}}{\Delta^{3/2}}\left(1+z_1\partial_{z_1}+z_2\partial_{z_2}\right)e^{A(z)\cdot x_+(t)}\ ,\label{eq:gen-moment-two}
    \end{align}
    where the last equality uses that $A(z)$ is homogeneous of degree two in $z$. We now compare the coefficients of $z_1^{\ell+m}z_2^{\ell-m}/\sqrt{(\ell+m)!(\ell-m)!}$ on both sides. On the left-hand sides this coefficient is the integral of $f_{\ell m}$. By the Herglotz identity~\eqref{eq:herglotz-scalar}, the coefficient of $e^{A(z)\cdot x_+(t)}$ is $\sqrt{4\pi/d_\ell}\,Y_\ell^m(x_+(t))$, and the operator $1+z_1\partial_{z_1}+z_2\partial_{z_2}$ multiplies this monomial, which has degree $2\ell$, by $d_\ell$. This yields~\eqref{eq:moment-zero} from~\eqref{eq:gen-moment-zero} and~\eqref{eq:moment-two} from~\eqref{eq:gen-moment-two}.

    For~\eqref{eq:moment-parts}, note that $f_{\ell m}$ is a Schwartz function, so we can integrate by parts without boundary terms:
    \begin{align}
        \int_{\mathbb{R}^2} \overline{\zeta}\,e^{-it\cdot\Phi(y)}\,(i\partial_k+\partial_q)f_{\ell m}(y)\,d^2y = -\int_{\mathbb{R}^2} f_{\ell m}(y)\,(i\partial_k+\partial_q)\left(\overline{\zeta}\,e^{-it\cdot\Phi(y)}\right)d^2y\ .
    \end{align}
    We have $(i\partial_k+\partial_q)\overline{\zeta} = i-i = 0$ and
    \begin{align}
        (i\partial_k+\partial_q)\,(t\cdot\Phi(y)) = i(-uk-vq)+(uq-vk) = -i(u-iv)\zeta\ ,
    \end{align}
    so $(i\partial_k+\partial_q)\,e^{-it\cdot\Phi(y)} = -(u-iv)\,\zeta\,e^{-it\cdot\Phi(y)}$, and the claim follows from $\overline{\zeta}\zeta=\abs{\zeta}^2$.
\end{proof}

We now state the continuum identity in oscillator variables. Let $q_r,p_r$ be the quadrature operators~\eqref{eq:quadrature} of the two oscillators, $\hat H=\hat N_1+\hat N_2+1$, and
\begin{align}
    \upsilon_0 = p_1+iq_2,\qquad \upsilon_1 = q_1+ip_2,\qquad W = \left(\ket{0}\otimes\upsilon_0+\ket{1}\otimes\upsilon_1\right)(2\hat H)^{-1/2}\ .\label{eq:spinor-lift-W}
\end{align}

\begin{corollary}\label{cor:oscillator-identity}
    The map $W$ is an isometry, and for all $\ell\geq0$ and $-\ell\leq m\leq\ell$,
    \begin{align}
        \left[(\id\otimes\mathcal{F}^{\otimes 2}U_\Phi U_{QHT}^{\otimes 2}P_1)\,W\ket{\ell,m}\right](t) = \ket{\chi(t)}\,\frac{2}{\Delta}\,Y_\ell^m(x_+(t)),\qquad \ket{\chi(t)} = \frac{\ket{0}+(u-iv)\ket{1}}{\sqrt{\Delta}}\ .\label{eq:oscillator-identity}
    \end{align}
    Moreover, $W=(M\otimes\id)V_{CG}$ and $\ket{\chi(t)} = M g_+(t)\ket{1}$, where $M=\frac{1}{\sqrt2}\begin{pmatrix}-i&i\\1&1\end{pmatrix}$ is unitary.
\end{corollary}
\begin{proof}
    Operators of different oscillators commute, so $\upsilon_0^\dagger\upsilon_0+\upsilon_1^\dagger\upsilon_1 = p_1^2+q_2^2+q_1^2+p_2^2 = 2\hat H$, and hence $W^\dagger W=\id$. Expressing the quadratures through $a_r,a_r^\dagger$ gives
    \begin{align}
        \upsilon_0 = \frac{-i}{\sqrt2}(a_1-a_2^\dagger)+\frac{i}{\sqrt2}(a_1^\dagger+a_2),\qquad \upsilon_1 = \frac{1}{\sqrt2}(a_1-a_2^\dagger)+\frac{1}{\sqrt2}(a_1^\dagger+a_2)\ ,
    \end{align}
    which is $W=(M\otimes\id)V_{CG}$ by the formula for $V_{CG}$ in \cref{sec:clebsch-gordan}. The identity $Mg_+(t)\ket{1}=\ket{\chi(t)}$ follows by inserting $g_+(t)\ket{1} = (-\overline{\beta_+(t)},\overline{\alpha_+(t)})^\top$.

    We turn to~\eqref{eq:oscillator-identity}. With the convention~\eqref{eq:continous-qft} we have $\mathcal{F}\psi_n=(-i)^n\psi_n$, so $U_{QHT}^{\otimes2}P_1 = (\mathcal{F}\otimes\id)U_{QHT}^{\otimes2}$ on the oscillator registers. Under $U_{QHT}$ the operators $q$ and $p$ act as $x$ and $-i\frac{d}{dx}$ by~\eqref{eq:hermite-recurrence-x} and~\eqref{eq:hermite-recurrence-derivative}, and by~\eqref{eq:posiiton-momentum-fourier-duality} the Fourier transform on the first oscillator turns them into $i\partial_k$ and $k$. Hence $\upsilon_0$ acts as multiplication by $k+iq=\zeta$ and $\upsilon_1$ as $i\partial_k+\partial_q$. Since $\hat H\ket{\ell,m}=d_\ell\ket{\ell,m}$,
    \begin{align}
        (\id\otimes U_{QHT}^{\otimes 2}P_1)\,W\ket{\ell,m} = \frac{1}{\sqrt{2d_\ell}}\left(\ket{0}\,\zeta f_{\ell m}+\ket{1}\,(i\partial_k+\partial_q)f_{\ell m}\right)\ .
    \end{align}
    Both components are odd functions of $y$. For an odd Schwartz function $h$, the change of variables in the proof of \cref{thm:spin_transform} gives
    \begin{align}
        (\mathcal{F}^{\otimes2}U_\Phi h)(t) = \frac{1}{2\pi\sqrt2}\int_{\mathbb{R}^2}\overline{\zeta}\,e^{-it\cdot\Phi(y)}\,h(y)\,d^2y\ .
    \end{align}
    Applying this to the first component and using~\eqref{eq:moment-two} gives $\frac{1}{2\pi\sqrt2}\frac{1}{\sqrt{2d_\ell}}\frac{8\pi\sqrt{d_\ell}}{\Delta^{3/2}}Y_\ell^m(x_+(t)) = \frac{1}{\sqrt\Delta}\frac{2}{\Delta}Y_\ell^m(x_+(t))$. By~\eqref{eq:moment-parts}, the second component gives the same expression multiplied by $u-iv$.
\end{proof}

Since $g_+(t)^{-1}M^{-1}\ket{\chi(t)}=\ket{1}$, \cref{cor:oscillator-identity} is equivalent to the first identity of the theorem in \cref{sec:continuum} on the chart $x_+$, and it proves that identity without \cref{lem:bargmann_inv_second}. The identity on the chart $x_-$ then follows from $g_-(u,v)=-iZg_+(-u,v)$ as in the proof of \cref{thm:spin_transform}.
\section{Quantum Algorithm}
\label{sec:grid-algorithm}

Our goal is to produce samples weighted by the spherical harmonic functions on the equiangular grid.
We first use two oscillators to obtain samples in stereographic coordinates. Then we combine nearby samples to recover one value at each equiangular point. The second step averages over a small
cap. We compensate for this averaging before we run the rest of the circuit, while we still have the degree $\ell$. 

Concretely, the circuit has eight steps. We list each of them below along with associated reasoning. 

\begin{enumerate}
    \item \emph{Preprocessing.} Prepare a chart qubit in $\ket{+}$. Its two values $\sigma \in \{+,-\}$ label two stereographic charts of the sphere, and all later steps are controlled on it. Then rotate the qubit $C_{\mathrm{corr}}$ so that $\ket{\ell,m}$ acquires the amplitude $1/(2\lambda_\ell)$. This cancels the factor $\lambda_\ell$ that the averaging in step~7 introduces, and it has to happen now, while the register still holds $\ell$.

    \item \emph{Clebsch-Gordan spinor embedding} (\cref{sec:clebsch-gordan}). Relabel $\ket{\ell,m}$ as the occupation numbers $\ket{\ell+m,\ell-m}$ of two oscillators, then apply the Clebsch--Gordan embedding $V_{CG}$ and the phase $P_\sigma$. The embedding adds one qubit, the spinor, and changes the total occupation by one. It absorbs the degree-dependent normalization $\sqrt{2\ell+1}$ that separates the oscillator states from the spherical harmonics. Applying that factor directly would cost $\Theta(\sqrt{B})$ rounds of amplitude amplification.

    \item \emph{Quantum Hermite transform} (\cref{sec:qht}). Apply a QHT to each oscillator register. This turns occupation numbers into wavefunctions: the registers now hold the samples $h_y\,G(h_y a)$ of a function $G$ on the plane, on a grid of spacing $h_y$. From here on the state is a sampled function, and much of the remaining work is a set of coordinate changes.

    \item \emph{Complex squaring and regridding} (\cref{sec:regridding}). By the continuum identity, the spherical wavefunction is the Fourier transform of $G$ in the squared coordinate $w = \Phi(y)$, and not in $y = (k,q)$ itself. We therefore move the amplitude at each grid point $a$ to the cell $b(a)$ of a uniform $w$-grid that contains $\Phi(h_y a)$, with weight proportional to $\overline{a}$. The weight combines the Jacobian of $\Phi$ with the factor $1/\zeta$ in the definition of $U_\Phi$. Many points $a$ are sent to the same cell, and their amplitudes add. We implement this by the weighted-sum circuit of \cref{sec:regridding}, which succeeds with amplitude $1/\alpha_{\mathrm{bin}}$ for an absolute constant $\alpha_{\mathrm{bin}}$.

    \item \emph{Fourier transform} (\cref{sec:stereographic-grid}). Apply a QFT to each coordinate of the $w$ register, and in the chart $\sigma = -$ reflect the first output coordinate. Together, steps~4 and~5 evaluate a Riemann sum for the Fourier integral \eqref{eq:direct-fourier-integral}. By the continuum identity of \cref{sec:continuum}, the amplitude at the grid point $t_d$ is proportional to the sample $h_t\,J(t_d)\,f(x_\sigma(t_d))$ of the spherical wavefunction in stereographic coordinates, attached to the spinor state $g_\sigma(t_d)\ket{1}$.

    \item \emph{Disentangling the spinor} (\cref{sec:disentangling-ancilla}). The spinor state depends on the position $t_d$ but not on the input. A rotation controlled on $d$ therefore returns the spinor to $\ket{0}$. We keep the points with $\abs{t_d} \leq 3/2$ in each chart and flag the rest. The two disks overlap, so that every cap of step~7 lies in a single chart.

    \item \emph{Converting to the equiangular grid} (\cref{sec:equiangular-grid}). The chart grids are much finer than the $N \times N$ output grid, so a single sample carries almost no amplitude. For each output point $x_s$ we instead sum the samples in a small cap around $x_s$, with a weight that vanishes at the boundary of the cap, and multiply by $\sqrt{\mu_s}$. By step~1, this weighted average of $f$ equals $f_0(x_s)/2$ exactly. This is a second use of the weighted-sum circuit, with success amplitude $1/\alpha_{\mathrm{cap}}$.

    \item \emph{Amplification} (\cref{sec:amp57-coherent}). On the branch where all flags are $\ket{0}$, steps~1--7 implement $S_{B,N}/\alpha$ up to an error $O(\eps)$, where $\alpha = 2\sqrt{2}\,\alpha_{\mathrm{bin}}\alpha_{\mathrm{cap}}$ does not depend on the input. Here the factor $2$ comes from step~1 and the factor $\sqrt{2}$ from the chart qubit. Since $S_{B,N}$ is an isometry, $O(\alpha)$ rounds of oblivious amplitude amplification remove the factor $1/\alpha$ and return all flag and work registers to $\ket{0}$.
\end{enumerate}

We now describe the preprocessing step in detail.

\paragraph{Preprocessing the input state.}
Let $\lambda_\ell$ be the factor by which cap averaging multiplies
a harmonic of degree $\ell$. In \cref{sec:equiangular-grid} we show
that $191/192\leq\lambda_\ell\leq1$ and that we can compute
$\lambda_\ell$ efficiently. We add a qubit $C_{\mathrm{corr}}$
and apply the rotation
\[
    \ket{\ell,m}\ket{0}_{C_{\mathrm{corr}}}
    \longmapsto
    \ket{\ell,m}\left(
       \frac{1}{2\lambda_\ell}\ket{0}
       +\sqrt{1-\frac{1}{4\lambda_\ell^2}}\ket{1}
    \right)_{C_{\mathrm{corr}}}.
\]
For input $\ket{c}=\sum_{\ell,m}c_{\ell m}\ket{\ell,m}$, write
\begin{equation}\label{eq:preprocessed-wavefunctions}
    f_0=\sum_{\ell,m}c_{\ell m}Y_\ell^m,\qquad
    f=\sum_{\ell,m}\frac{c_{\ell m}}{2\lambda_\ell}Y_\ell^m.
\end{equation}
These are the wavefunctions of the input and of the branch with
$C_{\mathrm{corr}}=0$, respectively. We do not measure that qubit.
Until \cref{sec:amp57-coherent}, we analyse the unnormalized branch
and leave the qubit untouched. We use $\eps$ for the internal
precision and $\epsilon$ for the requested output error.

\subsection{Clebsch-Gordan Embedding}\label{sec:clebsch-gordan}
\paragraph{Input:} number basis $\ket{\ell,m}$. \paragraph{Output:} Two oscillators in the number bases coupled to an ancilla. 

First, we convert $\ket{\ell,m}$ to its representation in the Schwinger model. This is simply
\begin{align}
    \ket{\ell,m}\mapsto \ket{\ell+m}\ket{\ell-m}\ ,
\end{align}
which can be readily accomplished with simple arithmetic. Next, we use the embedding from Lemma~\ref{lem:spin_weight_down} to encode this state into $V_{1/2}\otimes \mathcal{F}_{odd}$, where $V_{1/2}$ indicates a single qubit. Recall that this embedding is 
\begin{align*}
    V_{CG}^{(\ell)} & = \frac{1}{\sqrt{4\ell+2}}\begin{pmatrix}
        a_1 - a_2^\dagger \\
        a_1^\dagger + a_2
    \end{pmatrix}, \forall \ell > 0, \quad V_{CG}^{(0)}  = \frac{1}{\sqrt{2}}\begin{pmatrix}
        -a_2^\dagger\\
        a_1^\dagger
    \end{pmatrix}\ .
\end{align*}
Since the annihilation and creation operators are sparse in the number basis, this is a sparse isometry with efficiently computable entries (for which we can efficiently determine the non-zero entries) and can be efficiently implemented. We give a concrete implementation here for completeness. Note that $2\ell = n_1 + n_2$, where $n_1$ and $n_2$ are the number of occupied sites for the two oscillators (encoded here simply as integers).

\begin{lemma}\label{lem:cg-embedding}
    The Clebsch-Gordan embedding of Lemma~\ref{lem:spin_weight_down} can be implemented to error $\varepsilon$ with $O(\log B + \log^21/\varepsilon)$ gates, where $B$ is the band limit for $\ell$.
\end{lemma}
\begin{proof}
By padding with a single extra qubit per oscillator, we can represent a ``-1" state for each oscillator as well. This, of course, is not physical, but used temporarily by the algorithm below.
\begin{enumerate}
    \item Conditioned on the two values $n_1$ and $n_2$, prepare the ancilla in state
    \begin{align}
        \sqrt{\frac{\ell + 1}{2\ell+1}} \ket{0} + \sqrt{\frac{\ell}{2\ell+1}}\ket{1}\ ,
    \end{align}
    by performing $R_y(\theta)$ with $\theta := 2\arccos{\sqrt{\ell/(2\ell+1)}}$.

    \item Controlled on the ancilla being in state $\ket{1}$, subtract one from the state of each oscillator.

    \item Apply the rotation matrix
    \begin{align}
        \frac{1}{\sqrt{n_1 + n_2 + 2}}\begin{pmatrix}
            \sqrt{n_1+1} & \sqrt{n_2+1}\\
            -\sqrt{n_2+1} & \sqrt{n_1+1}
        \end{pmatrix}\ ,
    \end{align}
    to the ancilla. This is a $y$ rotation of angle $\varphi := -2\arctan{\sqrt{(n_2+1)/(n_1+1)}}$.

    \item Controlled on the ancilla being in state $\ket{0}$, add $1$ to $n_1$. Controlled on the ancilla being in state $\ket{1}$, add $1$ to $n_2$.

    \item Apply $X$ to the ancilla.
\end{enumerate}
    One can verify that this successfully implements $V_{CG}^{(\ell)}$ even for the special case of $\ell = 0$.

    All operations here are controlled arithmetic or single qubit rotations. Calculating the rotation angles requires computations on $O(\min\{ \log B, \log1/\varepsilon \})$ bits and $O(\log B + 
    \log^2 1/\varepsilon)$ gates. Implementing this rotation then requires another $O(\log^2 1/\varepsilon)$ gates. The single-qubit controlled addition/subtraction steps can be implemented with $O(\log B)$ gates.
\end{proof}

\subsection{Quantum Hermite Transform}\label{sec:qht}

\paragraph{Input:} Two oscillator registers in the occupation basis $\ket{n_1,n_2}$. 

\paragraph{Output:} Samples of two Hermite functions on a uniform grid $\calY\subset [-L_y,L_y)^2$.

The next step of the algorithm is to apply the quantum Hermite transform (QHT) on each register.
The embedding in \cref{sec:clebsch-gordan} changes the occupation by $\pm 1$. Therefore, the total occupation number after this step is at most $2B + 1$. We choose the ambient dimension $M_y$ of each QHT to be sufficiently large to guarantee error at most $\eps$ for indices up to $2B + 1$ according to \cite[Theorem 2]{hermite2025}. The Hermite transform constructs discretized hermite functions sampled over a grid with spacing $h_y = \sqrt{\frac{2\pi}{M_y}}$, giving it a total range of radius $L_y = \frac{M_yh_y}{2}$. Thus, writing
\[
S_y = \left\{-\frac{M_y}{2}, -\frac{M_y}{2}+1,\ldots, \frac{M_y}{2}-1\right\},
\]
our discrete uniform grid is
\[
\calY = \left\{ (j_1 h_y, j_2 h_y): (j_1,j_2) \in S_y^{2} \right\}
\]
Defining the (unnormalized) discrete Hermite states by
\begin{equation}
    \ket{\psi_n} = \sqrt{h_y} \sum_{j \in S_y} \psi_n(j h_y)\ket{j},
\end{equation}
the QHT gives a circuit $\qht$ that takes as input a normalized state vector
\[
\sum_{n=0}^{2B+1} \alpha_n \ket{n}
\]
and guarantees that 
\[
\norm{\qht \sum_{n=0}^{2B+1} \alpha_n\ket{n} - \sum_{n=0}^{2B+1} \alpha_n \ket{\psi_n}} \leq \eps.
\]
As such, applying the QHT to both registers approximately yields the state
\begin{equation}\label{eq:state-after-double-qht}
    h_y\sum_{j_1,j_2 \in S_y} \psi_{n_1}(j_1  h_y) \psi_{n_2}(j_2 h_y)\ket{j_1,j_2}.
\end{equation}

Performing each QHT with a maximum cutoff degree of $2B+1$ can be done in complexity $O((\log B + \log(1/\eps))^3\cdot \log(1/\eps))$, as it suffices to take $M_y = \poly(B,1/\eps)$ \cite[Theorem 2]{hermite2025}. The overall error in approximating the (unnormalized) state in equation \eqref{eq:state-after-double-qht} is bounded above by $(1 + \eps)^2 - 1 = \eps^2 + 2\eps = O(\eps)$. Thus the overall complexity of this step of the algorithm is
\[
O((\log B + \log(1/\eps))^3\cdot \log(1/\eps)).
\]

We now describe the continuum function that the two QHTs sample.
For chart $\sigma\in\{+,-\}$, use
$P_+=(-i)^{\hat N_1}$ and $P_-=(-i)^{\hat N_2}$, where $\hat N_i$
is the occupation operator of mode $i$. Let $U_{\rm H}$ denote the
continuum isometry that sends $\ket n$ to the Hermite function
$\psi_n$ with the sign convention of \cref{sec:continuum}.
We compensate for the factor $(-1)^n$ in the QHT convention by
a phase on $\ket n$ before the QHT. On a normalized input $\ket c$,
write
\[
    G=(U_{\rm H}\otimes U_{\rm H})P_\sigma V_{CG}\ket c .
\]
The two components $G_0,G_1$ correspond to the states of the spinor.
Because the three maps in this display are isometries, $\|G\|_2=1$.
The finite circuit returns the samples
$h_y\sum_a G(h_ya)\ket a$ up to the QHT error.
The embedding changes the total occupation $2\ell$ by one, so
\begin{equation}\label{eq:G-expansion}
    G_i(k,q)=
      \sum_{\substack{n_1+n_2\leq 2B+1\\ n_1+n_2\ {\rm odd}}}
          c^{(i)}_{n_1,n_2}\,\psi_{n_1}(k)\psi_{n_2}(q),
    \qquad \sum_{i,n_1,n_2}|c^{(i)}_{n_1,n_2}|^2=1.
\end{equation}

\subsection{Complex Squaring and Regridding}\label{sec:regridding}

\paragraph{Input:} Samples $h_y\,G(h_y a)$ of the function $G$ on the oscillator grid $\calY$ with spacing $h_y$.

\paragraph{Output:} Weighted sums of these samples over the cells of a uniform grid with spacing $h_w$ in the squared coordinate $w=\Phi(y)$. On the success branch the oscillator register is returned to $\ket{0}$, and the amplitude carries a constant factor $1/\alpha_{\mathrm{bin}}$.

We want to compute the Fourier samples of $U_\Phi G$ that lie
in the chart disk $|t|\leq 3/2$. We do not need a separate
approximation to $U_\Phi G$ on the entire intermediate grid.
Instead, we estimate the Fourier integral on the oscillator grid
itself. Write $y=(k,q)$, $\zeta=k+iq$, and
$\Phi(y)=-\zeta^2/2$. Changing variables gives
\begin{equation}\label{eq:direct-fourier-integral}
    \widehat{U_\Phi G}(t)=\frac1{2\pi}
    \int_{\mathbb R^2}e^{-it\cdot\Phi(y)}A(y)\,d^2y,
    \qquad A(y)=\frac{\overline{\zeta}}{\sqrt2}G(y).
\end{equation}
To see the factor in $A$, multiply $U_\Phi G(\Phi(y))$ by the
Jacobian $|\zeta|^2$ and divide by two for the two preimages.
The product $\overline{\zeta}G(y)$ is even because $G$ is odd.
In particular, $A$ is smooth at the origin even though the
formula for $U_\Phi G$ has a denominator there.

\paragraph{Grids.}
For internal precision $\eps$, let $R$ be the smallest power of two
at least $C(B+2)^2/\eps$, for a sufficiently large absolute constant
$C$. Use $M_y=R^6$ and $M_w=R^4$, with spacings
\[
  h_y=\sqrt{2\pi}/R^3,\qquad h_w=2\pi/R,\qquad h_t=1/R^3.
\]
The first spacing gives the QHT grid. The other two are
Fourier dual because $h_wh_t=2\pi/M_w$.
Write $Q=h_w/h_y^2=R^5$, and let
$I_M=\{-M/2,\ldots,M/2-1\}$ be the signed index set of a register
of size $M$. We keep oscillator addresses $a\in[-R^4,R^4)^2$.
The $w$-cell containing $\Phi(h_y a)$ has index
$b(a)=\lfloor -a^2/(2Q)\rfloor$, with the floor taken componentwise
and $a$ regarded as a Gaussian integer. All retained cells fit
in $I_{M_w}^{\times2}$ since $|\Phi(h_ya)|\le h_w R^3$.

\paragraph{Weighted sums.}
We use the following circuit for both changes of grid. For an
input address $a$, prepare a uniform superposition over $q_a$
candidate output addresses. For an output address $b$, suppose we
can also prepare a uniform superposition over $p_b$ candidate
input addresses. If every nonzero entry $W_{ba}$ occurs on both
lists, rotate a flag qubit to have success amplitude
$\sqrt{p_bq_a}\,W_{ba}/\alpha$ and undo the second preparation.
This implements $W/\alpha$ on the branch where the input address
and all auxiliary registers are zero, provided
$\sqrt{p_bq_a}|W_{ba}|\le\alpha$. Indeed, the two preparations contribute factors $1/\sqrt{q_a}$
and $1/\sqrt{p_b}$. They are isometries. If we change each
rotation amplitude by at most $\eps$, the diagonal map changes
by at most $\eps$ in operator norm. Composing with the two
preparations cannot increase this error. Lists can have
extra labels, provided there is a unique match for each nonzero
entry.

Here we use the matrix
\[
    W_{ba}=\mathbf 1_{\{b=b(a)\}}
          \frac{\overline a}{\sqrt2\,Q}
\]
for retained addresses, and zero elsewhere. Each input has a
single candidate output. For the reverse list, let $z$ be a
square root of $-Q(2b+1+i)$. For every contributing $a$,
\[
    |a-z|\,|a+z|\le\sqrt2 Q\le |z|^2.
\]
The larger distance is at least $|z|$, so the smaller is at most
$\sqrt2 Q/|z|$, and $|a|\le 2|z|$. Therefore the reverse list can
consist of two labelled squares around $\pm z$ of dyadic side
$L=\Theta(Q/|z|)$ with a sufficiently large constant. The centres
can be rounded to within one lattice unit since $Q/|z|=\Omega(\sqrt R)$
throughout the $w$ register. A fixed dyadic length is chosen by
comparing fourth powers, using $(Q/|z|)^4=Q^2/|2b+1+i|^2$.
The forward computation attaches the label of the first square
containing $a$, so overlap does not cause double counting.
The key point is that the factor $|a|$ in the matrix entry grows
with $|z|$, whereas the side of each square shrinks as $1/|z|$.
Using $p_b=2L^2$ and $|a|\leq2|z|$, we obtain
$\sqrt{p_b}|W_{ba}|=O(1)$. Call this bound $\alpha_{\mathrm{bin}}$.
To prepare a list, apply Hadamards to the offset bits, then add
the centre. Subtracting the centre from the prepared address
recovers the offset, so we can erase the offset register.
We use modular addresses for out-of-range entries and set their
rotation amplitudes to zero; each list square has side $o(M_y)$,
so no two offsets within the same square collide.

\subsection{Stereographic grid}\label{sec:stereographic-grid}

\paragraph{Input:} The weighted sums on the $w$ grid from \cref{sec:regridding}.

\paragraph{Output:} Samples $h_t\,\widehat{U_\Phi G}(t_d)$ of the Fourier transform on the dual grid with spacing $h_t$, for $|t_d|\leq 3/2$ and up to the factor $1/\alpha_{\mathrm{bin}}$. The grid coordinate $t=(u,v)$ is the stereographic coordinate of the chart.

Apply the two negative-sign QFTs from the $w$ grid to the $t$ grid,
and apply the phase $e^{-ih_w(t_1+t_2)/2}$ to account for cell
centres. Put $t_d=h_t d$ and $w_b=h_w(b+(1+i)/2)$.
Since the QFT normalization is $1/M_w=h_wh_t/(2\pi)$,
the success amplitude at $t_d$, before the factor
$1/\alpha_{\mathrm{bin}}$, is
\begin{equation}\label{eq:direct-riemann}
    \frac{h_t}{2\pi}\sum_{a\ \mathrm{retained}}
        h_y^2 e^{-it_d\cdot w_{b(a)}}A(h_y a).
\end{equation}
Here we used $h_wh_yW_{b(a),a}=h_y^2\overline{\zeta(h_ya)}/\sqrt2$.

\begin{proposition}\label{prop:fourier-step}
On the output addresses with $|t_d|\le 3/2$, the circuit of
\cref{sec:qht,sec:regridding,sec:stereographic-grid} approximates
the samples $h_t\widehat{U_\Phi G}(t_d)/\alpha_{\mathrm{bin}}$
in the clean success branch with operator-norm error $O(\eps)$.
Its gate and qubit counts are polynomial in
$\log(B+2)+\log(1/\eps)$.
\end{proposition}

\begin{proof}
The two QHTs and the weighted-sum rotation amplitudes introduce
$O(\eps)$ error. The grid size $R^6$ meets the QHT requirement of
\cite[Theorem~19 in the full version]{hermite2025}:
after padding the input dimension to
$D_H=O(B+1+\log(1/\eps))$, it suffices to have
$M_y\ge cD_H^{9/4}\eps^{-13/4}$.

It remains to bound the difference between the sum
\eqref{eq:direct-riemann} and the integral
\eqref{eq:direct-fourier-integral}. There are three errors:
discarding the tail, replacing the phase on each cell, and
replacing $A$ by its sample. By \cref{eq:G-expansion},
$A$ has at most $2B+2$ excitations and
$\|A\|_2=O(\sqrt{B+2})$. Each coordinate multiplication or
derivative costs another factor $O(\sqrt{B+2})$ by the Hermite
ladder relations. Cauchy--Schwarz with $(1+|y|^2)^{-1}$ gives
$\|A\|_1=O((B+2)^2)$ and bounds its $L^1$ tail beyond radius
$R$ by $O((B+2)^2/R)$. Applying the same argument in Fourier
variables to $A$ and its first derivatives, then applying Fourier
inversion, gives $\|A\|_{C^1}=O((B+2)^2)$. These estimates hold
for every normalized input, including the spinor register.

On each retained cell, replacing the phase by its value at
$w_{b(a)}$ costs $O(Rh_y+h_w)$ times the $L^1$ mass because
$|t|\le 3/2$. Replacing $A$ by its value at the sample costs
$O(R^2h_y\|\nabla A\|_\infty)$ after summing over the square.
Including the tail, the total integral error is
$O((B+2)^2/R)=O(\eps)$. The factor $h_t$ and the
$O(h_t^{-2})$ addresses in the disk then give $O(\eps)$ in
Euclidean norm. All computations use a number of bits polynomial
in $\log R$.
\end{proof}

In the minus chart we finally negate the first index $d_1$ modulo $M_w$. This is the reflection $u\mapsto -u$ in the continuum identity of \cref{thm:continuum-identity}. It preserves the disk $|t_d|\le 3/2$, and the one index it does not negate, $d_1=-M_w/2$, lies outside that disk.

\subsection{Disentangling the ancilla}
\label{sec:disentangling-ancilla}

\paragraph{Input:} Stereographic coordinates $t=(u,v)$,
together with the spinor and chart qubits.
\paragraph{Output:} The spherical harmonic wavefunction
in the two overlapping chart disks, with the spinor disentangled.

Recall from Section~\ref{sec:continuum} that, after
applying the Fourier transforms and the reflection
on the minus chart, the resulting wavefunction is
\begin{equation}
    g_\sigma(t)\ket{1}\,
    J(t)f(x_\sigma(t)),
\end{equation}
where $g_\sigma(t)\in SU(2)$ is the
position-dependent spinor introduced earlier, and
\[
    J(t)=\frac{2}{1+|t|^2}.
\]

Thus, the spinor is still entangled with the
coordinate registers. However, since $g_\sigma(t)$
depends only on the chart and the coordinates,
we can remove it using a controlled rotation.

More precisely, we compute $g_\sigma(t)$ from
the coordinate registers and apply
$g_\sigma(t)^\dagger$ to the spinor qubit.
This gives
\begin{align}
    g_\sigma(t)\ket{1}\,
    J(t)f(x_\sigma(t))
    &\longmapsto
    \ket{1}\,J(t)f(x_\sigma(t)).
\end{align}
We then apply an $X$ gate to return the spinor
to $\ket{0}$, and uncompute the arithmetic
registers used to implement the rotation.

Notice that the relative phase between the two
charts must be preserved. In particular,
\[
    g_-(u,v)=-iZg_+(-u,v),
\]
so we implement the corresponding inverse
rotations with these exact phases.

The cap conversion will need samples slightly past the equator of
each chart. We retain $|t_d|\le3/2$ in both charts, with no
tie-breaking between them. An integer comparison
$4(d_1^2+d_2^2)\le 9R^6$ computes this flag exactly.

\paragraph{Implementing the rotations.} The following lemma makes this step precise. We compute the disk flag first and apply the rotation only on the grid points with $\abs{t_d} \leq 3/2$.

\begin{lemma}\label{lem:decoding-rotation}
    There is a circuit $\mathrm{Dec}$, acting on the chart qubit, the ancilla qubit of the Clebsch--Gordan embedding, the register holding $d$, and a workspace that it returns to $\ket{0}$, such that for every chart $\sigma$, every $d$ with $\abs{t_d} \leq 3/2$ and every state $\ket{\chi}$ of the ancilla qubit,
    \begin{equation}
        \norm{\mathrm{Dec}\,\ket{\sigma}\ket{\chi}\ket{d}\ket{0} - \ket{\sigma}\big(X g_\sigma(t_d)^\dagger\ket{\chi}\big)\ket{d}\ket{0}} \leq \eps .
    \end{equation}
    The circuit uses a number of gates polynomial in $\log B$ and $\log(1/\eps)$. Since $\mathrm{Dec}$ is controlled on $\sigma$ and $d$, the same bound holds in operator norm on the span of these states.
\end{lemma}
\begin{proof}
Fix $\sigma$ and $d$ with $|t_d|\le 3/2$. To implement
$Xg_\sigma(t_d)^\dagger$, we compute the angles of three rotations
from the first column of $g_\sigma(t_d)$.

Write $t_d=(u,v)=2^{-p_t}(d_1,d_2)$. The two entries in the first
column have the same positive denominator. The real and imaginary
parts of their numerators are integer combinations of $1,u,v$.
Multiplying both numerators by $2^{p_t}$ gives two numbers $A$ and
$C$ whose real and imaginary parts we compute exactly from
$2^{p_t},d_1,d_2$. The first column is
$(A,C)^{\mathsf T}/\sqrt{|A|^2+|C|^2}$.

Let $a=\arg A$, $b=\arg C$, and $\theta=2\arg(|A|+i|C|)$.
We set $\arg 0=0$, since the phase of a zero entry does not affect
the column. To compute the argument of a nonzero number, we use
the signs of its real and imaginary parts to determine the quadrant.
Within that quadrant, we recover the angle from the arctangent of
the smaller absolute value divided by the larger.

The first column of $R_z(b-a)R_y(\theta)R_z(-a-b)$ is
$(e^{ia}\cos(\theta/2),e^{ib}\sin(\theta/2))^{\mathsf T}$.
This agrees with the first column of $g_\sigma(t_d)$, and the first
column determines an $\mathrm{SU}(2)$ matrix. We therefore invert
the three rotations and apply $X$, as in the circuit below.

\begin{algorithm}[H]
\caption{The decoding circuit $\mathrm{Dec}$}
\begin{algorithmic}[1]
    \State Compute the flag for $|t_d|\le 3/2$ from $d$.
    \If{the flag is set}
        \State Compute $a,b,\theta$ from $\sigma,d$ to accuracy
               $\delta=\epsilon/12$.
        \State Apply $R_z(a-b)$, $R_y(-\theta)$, $R_z(a+b)$, and $X$
               to the ancilla, in that order, using the computed angles.
        \State Reverse the angle computation.
    \EndIf
    \State Clear the flag by reversing its computation.
\end{algorithmic}
\end{algorithm}

The angle approximations change the three rotation angles by at most
$2\delta,\delta,2\delta$, respectively. Changing a rotation angle by
$e$ changes that rotation by at most $|e|/2$ in operator norm, so
the errors add to at most $5\delta/2$. Synthesizing the rotations to
total error at most $\epsilon/2$ keeps the error below $\epsilon$.

The arithmetic uses $O(\log M_w+\log(1/\epsilon))$ bits. We implement
each angle using one fixed controlled rotation per bit. The arithmetic
and synthesis therefore use a number of gates polynomial in $\log B$
and $\log(1/\epsilon)$.
\end{proof}

\paragraph{Accuracy of the stereographic samples.}
For an input $\ket{c}$ with wavefunction $f_0$, define the samples
in both charts by
\[
    (S_t\ket{c})_{\sigma,d}
    = \mathbf{1}_{\{|t_d|\le 3/2\}}\,
      h_t J(t_d) f_0(x_\sigma(t_d)).
\]
Let $A_{\mathrm{pre}}$ be the map before cap conversion, on the
branch where all registers except the chart and position registers
are zero. Restrict its output to $|t_d|\le 3/2$, with zero entries
outside the disk.

\begin{proposition}\label{prop:pre-map}
On the bandlimited input space,
\[
    \left\|A_{\mathrm{pre}}-
    \frac{S_t}{\sqrt{2}\,\alpha_{\mathrm{bin}}}\right\|_{\mathrm{op}}
    = O(\eps).
\]
\end{proposition}

\begin{proof}
Prepare the two chart labels with equal amplitudes. In each chart,
Proposition~15 gives the Fourier samples on $|t_d|\le 3/2$ with
normalization $1/\alpha_{\mathrm{bin}}$ and error $O(\eps)$.
Reflect the first coordinate in the minus chart and apply
$\mathrm{Dec}$. The continuum identity identifies the resulting
samples as $h_t J(t_d) f_0(x_\sigma(t_d))$, with the spinor in
$\ket{0}$. The reflection preserves the disk, and
\cref{lem:decoding-rotation} bounds the decoding error uniformly
over its addresses. The errors from the Clebsch--Gordan embedding,
the Fourier samples, and the decoding add by the triangle
inequality. The factor $1/\sqrt{2}$ comes from preparing the
chart qubit.
\end{proof}

\subsection{Conversion to the equiangular grid}
\label{sec:equiangular-grid}

The grid of \cref{sec:disentangling-ancilla} is much finer than
the output grid. Taking just one chart sample per output address
would lose too much amplitude. Instead, we average the samples in a small cap around
each target. We choose a weight that vanishes at the cap boundary.
The same error estimate then applies whether a cell lies inside
the cap or crosses its boundary. We recover the original point
values by using the correction from the start of \cref{sec:grid-algorithm}.

\subsubsection{The equiangular representation}
Before describing our construction, let us first specify
the transformation that we aim to implement.
Recall that $N$ is the smallest power of two satisfying
$N\geq 2B+2$. We label the points of the equiangular grid
by $s=(j,k)$, where $0\leq j,k<N$, and define
\begin{align}
    \theta_j=\frac{\pi j}{N},
    \qquad
    \varphi_k=\frac{2\pi k}{N}.
    \label{eq:cap52-target-angles}
\end{align}
The corresponding points on the sphere are given by
\begin{align}
    x_s=
    (\sin\theta_j\cos\varphi_k,
    \sin\theta_j\sin\varphi_k,
    \cos\theta_j).
    \label{eq:cap52-target-nodes}
\end{align}
We associate with each point the Driscoll--Healy quadrature
weight~\cite{DriscollHealy94}, defined as
\begin{align}
    q_j&=\frac{4}{N}\sin\theta_j
    \sum_{r=0}^{N/2-1}
    \frac{\sin((2r+1)\theta_j)}{2r+1},
    \qquad
    \mu_s=\frac{2\pi}{N}q_j.
    \label{eq:cap52-dh-weights}
\end{align}
The advantage of this choice of quadrature weights is that
the inner products between spherical harmonics of degree
at most $B$ are preserved exactly upon discretization.
More precisely, as we show in Lemma~\ref{lem:cap52-dh},
\begin{align}
    \sum_s \mu_s
    \overline{Y_\ell^m(x_s)}Y_{\ell'}^{m'}(x_s)
    =\delta_{\ell,\ell'}\delta_{m,m'}
    \label{eq:cap52-discrete-orthogonality}
\end{align}
for all $0\leq\ell,\ell'\leq B$, $|m|\leq\ell$, and
$|m'|\leq\ell'$. Moreover, the quadrature weights are
positive except for the addresses corresponding to the
north pole ($j=0$), where they vanish, and satisfy
\begin{align}
    \sum_s\mu_s=4\pi.
    \label{eq:cap52-total-weight}
\end{align}

Recall that $f_0$ in Eq.~\eqref{eq:preprocessed-wavefunctions}
denotes the spherical wavefunction associated with the
original input state $|c\rangle$. It follows from
Eq.~\eqref{eq:cap52-discrete-orthogonality} that the map
\begin{align}
    S_{B,N}|c\rangle
    =\sum_s\sqrt{\mu_s}\,f_0(x_s)|s\rangle
    \label{eq:cap52-target-map}
\end{align}
is an isometry, i.e.,
$S_{B,N}^\dagger S_{B,N}=I$.
Our goal is therefore to obtain the state in
Eq.~\eqref{eq:cap52-target-map} starting from the stereographic
samples from \cref{sec:disentangling-ancilla}, up to a small
approximation error and an overall normalization factor
independent of the input state. Moreover, our circuit will
return the chart and stereographic registers to the all-zero
state on the successful branch, so that the contributions
from different stereographic points can add coherently.

\subsubsection{Recovering point values from spherical cap averages}

Set $r=1/(2N)$. For $x,y\in S^2$, let
\[
    \kappa(x,y)=\frac{2}{\pi r^2}
      \left(1-\frac{|x-y|^2}{r^2}\right)_+ ,
    \qquad a_+=\max(a,0).
\]
This kernel integrates to one in $y$ and is supported on the cap
of chord radius $r$ about $x$. Its weight vanishes at the boundary.
Write $\mathcal C f(x)=\int_{S^2}\kappa(x,y)f(y)\,d\Omega(y)$.
By rotational invariance, $\mathcal C$ is scalar on the
degree-$\ell$ spherical harmonics. Evaluating it on the zonal
harmonic at its pole gives
\begin{equation}\label{eq:cap52-correction-definition}
    \lambda_\ell=2\int_0^1(1-v)P_\ell(1-r^2v/2)\,dv.
\end{equation}
In particular, the preprocessing in \cref{sec:grid-algorithm}
gives $\mathcal C f=f_0/2$ exactly. The proof and precision bound
for evaluating $\lambda_\ell$ are in
\cref{lem:cap52-correction-evaluation}.

\subsubsection{Computing cap averages from stereographic samples}

For a target $s$, choose $\sigma_s$ so that
$\sigma_s x_{s,1}\ge 0$, with ties assigned to the plus chart.
If $y$ contributes to the cap, then $\sigma_s y_1\ge-r$.
Its chart coordinate consequently satisfies
$|t|^2\le(1+r)/(1-r)<(3/2)^2$. This lets us use just one chart
per target, even when a cap crosses the equator between charts.

Let $u=(\sigma,d)$ denote a chart-grid address. On the successful
branch of \cref{sec:disentangling-ancilla}, the samples are
proportional to $h_tJ(t_d)f(x_\sigma(t_d))$, with
$J(t)=2/(1+|t|^2)$. We apply the matrix
\[
    K_{su}=\mathbf 1_{\{\sigma=\sigma_s,\ |t_d|\le3/2\}}
      \sqrt{\mu_s}\,h_tJ(t_d)\,\kappa(x_s,x_\sigma(t_d)).
\]
Multiplying by the chart sample supplies $h_t^2J(t_d)^2$,
the area weight in this chart. The sum thus approximates
$\sqrt{\mu_s}\,\mathcal C f(x_s)$. The following estimate controls
the error over all output addresses at once.

\begin{proposition}\label{prop:cap52-quadrature}
Let $\Lambda$ be diagonal in the harmonic basis, with eigenvalue
$\lambda_\ell$ on degree $\ell$. For the chart sampling map $S_t$
from \cref{prop:pre-map}, we have
\begin{equation}\label{eq:cap52-main-quadrature}
    \|KS_t-S_{B,N}\Lambda\|_{\rm op}=O(h_tN^2).
\end{equation}
\end{proposition}
\begin{proof}
It suffices to bound the quadrature error at each target before
multiplying by $\sqrt{\mu_s}$: the sum of the $\mu_s$ is $4\pi$.
Fix a unit coefficient vector with wavefunction $f$. The addition theorem gives
$\|f\|_\infty=O(N)$ and $\|\nabla f\|_\infty=O(N^2)$.
For the latter, the sum of squared gradients over the degree-$\ell$
harmonics is rotation invariant, and its integral is
$(2\ell+1)\ell(\ell+1)$. Cauchy--Schwarz yields the claimed
bound after summing over $\ell$.

In the chosen chart the integrand is
$J(t)^2\kappa(x_s,x_{\sigma_s}(t))f(x_{\sigma_s}(t))$.
The kernel is $O(N^2)$ and is $O(N^3)$-Lipschitz, also across
its boundary because it is the positive part of a smooth
function with bounded gradient there. Thus the integrand is
$O(N^4)$-Lipschitz, including across the cap boundary.
The support and the cells it intersects have total area
$O(N^{-2})$: the chart and its inverse have bounded derivatives
there, and $h_t\ll r$. The error of the chart Riemann sum is
therefore $O(h_tN^2)$ at each $s$ before the factor $\sqrt{\mu_s}$.
Since $\sum_s\mu_s=4\pi$, the errors have Euclidean norm
$O(h_tN^2)$, uniformly over normalized inputs.
\end{proof}

\subsubsection{Quantum implementation of the cap averaging operator}
\label{sec:cap52-implementation}

We implement the matrix $K$ from the preceding subsection using the
weighted-sum circuit of \cref{sec:regridding}. For each chart address $u$, we
need a list of $q_u$ candidate targets. For each target $s$, we need
a list of $p_s$ candidate chart addresses. Every pair with
$K_{su}\ne 0$ must appear once in each list.

\paragraph{Chart addresses for a target.}
Let $t_s$ be the coordinate of $x_s$ in chart $\sigma_s$. If a chart
point $x_{\sigma_s}(t)$ contributes to the cap, the stereographic
distance identity gives
\[
    |t-t_s|
    =\frac12 |x_{\sigma_s}(t)-x_s|
       \sqrt{(1+|t|^2)(1+|t_s|^2)}
    \le \frac{r}{\sqrt{1-r}}.
\]
We take a square with power-of-two side length
$\Theta(1/(Nh_t))$ in lattice units and centre rounded to within
one lattice unit of $t_s/h_t$. With a sufficiently large constant
in the side length, the square contains every contributing chart
address. The list has $p_s=O((Nh_t)^{-2})$ entries.

\paragraph{Targets for a chart address.}
A contributing target is within angular distance $\pi r/2$ of the
chart point. Their colatitudes therefore differ by at most one
quarter of a row spacing. We compute the colatitude to within one
eighth of a row spacing and round to the nearest row. This finds
the only possible row. Rows $0$ and $N$ can use dummy lists: row $0$
has zero weight, and row $N$ is not on the output grid.

For an interior row $j$, put $d_j=\min(j,N-j)$. The projection of
$x_s$ onto the equatorial plane has norm $\sin\theta_j\ge 2d_j/N$.
The projection of a contributing chart point lies within distance
$r$ of it, so their longitudes differ by $O(1/d_j)$. We take a cyclic
interval of $q_u=\Theta(N/d_j)$ columns, with its length rounded up
to a power of two and capped at $N$. The interval allows for an
error of one eighth of a column spacing in the longitude before
rounding. If the rounded row is interior, the chart point's
equatorial projection has norm $\Omega(1/N)$, so we can compute
its angles to the required precision. The column index determines
the target chart exactly, with ties assigned to the plus chart.

We prepare either list by applying Hadamards to the offset bits and
shifting the resulting address. Since $r=1/(2N)$, we have
$\kappa=O(N^2)$. The weight bound in Lemma~20 then gives
$|K_{su}|=O(Nh_t\sqrt{\sin\theta_j})$. Using
$p_s=O((Nh_t)^{-2})$, we obtain
\[
    \sqrt{p_s q_u}\,|K_{su}|
    =O\!\left(\sqrt{q_u\sin\theta_j}\right)
    =O(1),
\]
since $q_u=O(N/d_j)$ and $\sin\theta_j\le \pi d_j/N$.
Let $\alpha_{\mathrm{cap}}$ be a constant upper bound.

\begin{algorithm}[H]
\caption{Cap averaging on the equiangular grid}
\begin{algorithmic}[1]
    \State Given the chart address $u$, prepare a uniform superposition
           over the $q_u$ candidate targets $s$.
    \State Rotate a flag so that its amplitude on $\lvert 0\rangle$
           is $\sqrt{p_s q_u}\,K_{su}/\alpha_{\mathrm{cap}}$.
           Use zero amplitude for invalid pairs.
    \State Uncompute the arithmetic used by the rotation.
    \State Controlled on $s$, apply the inverse of the uniform
           preparation of its list of $p_s$ chart addresses.
\end{algorithmic}
\end{algorithm}

On the branch where the chart address and the auxiliary registers
are zero, the two list preparations contribute factors
$1/\sqrt{q_u}$ and $1/\sqrt{p_s}$. The resulting block is
$K/\alpha_{\mathrm{cap}}$. We evaluate the quadrature weights using
Lemma~23 and the other factors using Lemma~22. The positive part in
$\kappa$ lets us evaluate the weight without deciding whether a point
lies exactly on the cap boundary. With a number of bits and gates
polynomial in $\log R$, we compute each rotation amplitude to
accuracy $\epsilon$. By the weighted-sum argument of \cref{sec:regridding},
the success block then differs from $K/\alpha_{\mathrm{cap}}$ by
at most $\epsilon$ in operator norm.

\paragraph{Combining the maps.}
We pass the chart samples to the cap circuit and keep the workspace
of the first circuit separate from that of the second. Let
$A_{\mathrm{cap}}$ be the map from chart addresses to target addresses
obtained by taking the output amplitudes for which the chart register
and the cap workspace are zero. Since the cap circuit does not touch
the first workspace, the amplitudes with both workspaces zero are
given by $A_{\mathrm{cap}}A_{\mathrm{pre}}$.

By \cref{prop:pre-map}, $A_{\mathrm{pre}}$ approximates
$S_t/(\sqrt{2}\,\alpha_{\mathrm{bin}})$ to error $O(\eps)$.
The cap circuit approximates $K/\alpha_{\mathrm{cap}}$ to the same
accuracy. Taking only the amplitudes with workspace zero cannot
increase the norm, so the errors from the two circuits add to
$O(\eps)$. \Cref{prop:cap52-quadrature} lets us replace $KS_t$ by
$S_{B,N}\Lambda$ at an additional cost of $O(h_tN^2)=O(\eps)$.
We obtain
\[
    \left\|A_{\mathrm{cap}}A_{\mathrm{pre}}
       - \frac{S_{B,N}\Lambda}
              {\sqrt{2}\,\alpha_{\mathrm{bin}}\alpha_{\mathrm{cap}}}
    \right\|_{\mathrm{op}}
    = O(\eps).
\]

Finally, we include the preprocessing of \cref{sec:grid-algorithm}. Let
$U_{\mathrm{grid}}$ be the circuit of steps~1--7, let $J_{\mathrm{in}}$
be the isometry that adjoins all auxiliary registers in the state
$\ket{0}$ to the input register, and let $J_{\mathrm{out}}$ be the
corresponding isometry for the output register $\ket{s}$. On the branch
$C_{\mathrm{corr}}=0$ the preprocessing applies $\Lambda^{-1}/2$, which
has norm at most $96/191$ and cancels $\Lambda$. With
$\alpha=2\sqrt2\,\alpha_{\mathrm{bin}}\alpha_{\mathrm{cap}}$, there is
therefore an $\varepsilon_{\mathrm{grid}}=O(\eps)$ such that
\begin{equation}\label{eq:cap52-before-amplification}
    \left\|J_{\mathrm{out}}^\dagger U_{\mathrm{grid}}J_{\mathrm{in}}
       -\frac{S_{B,N}}{\alpha}\right\|_{\mathrm{op}}
    \leq\frac{\varepsilon_{\mathrm{grid}}}{\alpha}.
\end{equation}

\subsubsection{Coherent amplitude amplification}
\label{sec:amp57-coherent}

It remains to remove the factor $1/\alpha$ without measuring any of the
flag qubits. Since $S_{B,N}$ is an isometry, we can use robust oblivious
amplitude amplification~\cite[Corollary~42]{GilyenArunachalamWiebe2019}.

Choose a positive even integer $k\geq\pi\alpha/4$ with $k=O(\alpha)$,
and let $\theta=\pi/(4k+2)$. We introduce one additional qubit and a
rotation $R_{\mathrm{amp}}$ such that $\langle 0|R_{\mathrm{amp}}|0\rangle=\alpha\sin\theta$.
Such a rotation exists because $\alpha\sin\theta\leq\alpha\theta<1$.
Write $\widetilde U=U_{\mathrm{grid}}\otimes R_{\mathrm{amp}}$ and
$\widetilde J_a=J_a\otimes|0\rangle$ for $a\in\{\mathrm{in},\mathrm{out}\}$.
By \cref{eq:cap52-before-amplification},
\[
    \left\|\widetilde J_{\mathrm{out}}^\dagger
    \widetilde U\widetilde J_{\mathrm{in}}
    -\sin\theta\,S_{B,N}\right\|_{\mathrm{op}}
    \leq\sin\theta\,\varepsilon_{\mathrm{grid}}.
\]
Let $P_a=\widetilde J_a\widetilde J_a^\dagger$ and set
\[
    \mathcal G=\widetilde U(2P_{\mathrm{in}}-I)\widetilde U^\dagger
    (2P_{\mathrm{out}}-I).
\]
The map $\widetilde J_{\mathrm{out}}S_{B,N}$ is an isometry.
Hence there exists a unitary $V$ such that
$V\widetilde J_{\mathrm{in}}=\widetilde J_{\mathrm{out}}S_{B,N}$.
To apply Corollary~42 of \cite{GilyenArunachalamWiebe2019}, we need
the following inequality for every unit vector $|\psi\rangle$ in the
range of $P_{\mathrm{in}}$:
\[
    \|P_{\mathrm{out}}\widetilde U|\psi\rangle
    -\sin\theta\,V|\psi\rangle\|
    \leq\sin\theta\,\varepsilon_{\mathrm{grid}}.
\]
This follows from the bound above. Let $U_{\mathrm{amp}}=\mathcal G^k\widetilde U$.
For $\varepsilon_{\mathrm{grid}}\leq1/2$, the corollary gives
\[
    \|U_{\mathrm{amp}}\widetilde J_{\mathrm{in}}
    -\widetilde J_{\mathrm{out}}S_{B,N}\|_{\mathrm{op}}
    \leq 10\varepsilon_{\mathrm{grid}}.
\]
We do not need to implement $V$.

We implement the two reflections by checking whether the relevant
auxiliary registers are zero. For the input reflection we also check
that $0\leq\ell\leq B$ and $|m|\leq\ell$. We uncompute the tests after
each phase flip. We synthesize $R_{\mathrm{amp}}$ to operator-norm error at most
$\eta_{\mathrm{amp}}/(2k+1)$ and reverse its gate sequence to implement
its inverse. The circuit uses $R_{\mathrm{amp}}$ or $R_{\mathrm{amp}}^\dagger$ a total of $2k+1$ times.
By the triangle inequality, the resulting circuit
$\widehat U_{\mathrm{amp}}$ satisfies
\begin{equation}
    \left\|\widehat U_{\mathrm{amp}}\widetilde J_{\mathrm{in}}
    -\widetilde J_{\mathrm{out}}S_{B,N}\right\|_{\mathrm{op}}
    \leq 10\varepsilon_{\mathrm{grid}}+\eta_{\mathrm{amp}}.
    \label{eq:amp57-final-state}
\end{equation}
Choosing $\varepsilon_{\mathrm{grid}}\leq\min\{1/2,\varepsilon/20\}$ and $\eta_{\mathrm{amp}}\leq\varepsilon/2$
gives the desired equiangular representation, with all auxiliary
registers returned to zero up to error $\varepsilon$.
Since $\alpha$ is constant, the number of calls to $U_{\mathrm{grid}}$
and its inverse is constant. The reflections and the synthesis of $R_{\mathrm{amp}}$
require a number of gates polynomial in the number of qubits and
$\log(1/\varepsilon)$. Thus amplitude amplification preserves the
polylogarithmic gate and qubit bounds of the preceding construction.

\newpage
\DeclareUrlCommand{\Doi}{\urlstyle{sf}}
\renewcommand{\path}[1]{\small\Doi{#1}}
\renewcommand{\url}[1]{\href{#1}{\small\Doi{#1}}}
\bibliographystyle{alphaurl}
\bibliography{refs}

\newcommand{\etalchar}[1]{$^{#1}$}
\begin{thebibliography}{DMB{\etalchar{+}}25}

\bibitem[Ben73]{qshtBennett1973}
Charles~H. Bennett.
\newblock Logical reversibility of computation.
\newblock {\em IBM Journal of Research and Development}, 17(6):525--532, 1973.
\newblock \href {https://doi.org/10.1147/rd.176.0525} {\path{doi:10.1147/rd.176.0525}}.

\bibitem[BJK19]{BruckmannJansenKuehn2019}
Falk Bruckmann, Karl Jansen, and Stefan K{\"u}hn.
\newblock {$O(3)$ nonlinear sigma model in $1+1$ dimensions with matrix product states}.
\newblock {\em Physical Review D}, 99:074501, 2019.
\newblock \href {https://arxiv.org/abs/1812.00944} {\path{arXiv:1812.00944}}, \href {https://doi.org/10.1103/PhysRevD.99.074501} {\path{doi:10.1103/PhysRevD.99.074501}}.

\bibitem[BKB{\etalchar{+}}26]{Babbush2026GrandChallenge}
Ryan Babbush, Robbie King, Sergio Boixo, William Huggins, Tanuj Khattar, Guang~Hao Low, Jarrod~R. McClean, Thomas O'Brien, and Nicholas~C. Rubin.
\newblock Grand challenge of quantum applications.
\newblock {\em PRX Quantum}, 7:020101, 2026.
\newblock URL: \url{https://arxiv.org/abs/2511.09124}, \href {https://doi.org/10.1103/6r9l-lynr} {\path{doi:10.1103/6r9l-lynr}}.

\bibitem[BMOC16]{BeltranMarzoOrtega2016}
Carlos Beltr{\'a}n, Jordi Marzo, and Joaquim Ortega-Cerd{\`a}.
\newblock Energy and discrepancy of rotationally invariant determinantal point processes in high dimensional spheres.
\newblock {\em Journal of Complexity}, 37:76--109, 2016.
\newblock \href {https://arxiv.org/abs/1511.02535} {\path{arXiv:1511.02535}}, \href {https://doi.org/10.1016/j.jco.2016.08.001} {\path{doi:10.1016/j.jco.2016.08.001}}.

\bibitem[Boy16]{Boyle_2016}
Michael Boyle.
\newblock How should spin-weighted spherical functions be defined?
\newblock {\em Journal of Mathematical Physics}, 57(9), September 2016.
\newblock URL: \url{http://dx.doi.org/10.1063/1.4962723}, \href {https://doi.org/10.1063/1.4962723} {\path{doi:10.1063/1.4962723}}.

\bibitem[CLO21]{ChildsLiuOstrander2021}
Andrew~M. Childs, Jin-Peng Liu, and Aaron Ostrander.
\newblock High-precision quantum algorithms for partial differential equations.
\newblock {\em Quantum}, 5:574, 2021.
\newblock URL: \url{https://arxiv.org/abs/2002.07868}, \href {https://doi.org/10.22331/q-2021-11-10-574} {\path{doi:10.22331/q-2021-11-10-574}}.

\bibitem[DH94]{DriscollHealy94}
James~R. Driscoll and Dennis~M. Healy.
\newblock Computing {Fourier} transforms and convolutions on the {2-Sphere}.
\newblock {\em Advances in Applied Mathematics}, 15(2):202--250, 1994.
\newblock \href {https://doi.org/10.1006/aama.1994.1008} {\path{doi:10.1006/aama.1994.1008}}.

\bibitem[{\relax DLMF}]{NIST:DLMF}
{\it NIST Digital Library of Mathematical Functions}.
\newblock \url{https://dlmf.nist.gov/}, Release 1.2.8 of 2026-09-15.
\newblock F.~W.~J. Olver, A.~B. {Olde Daalhuis}, D.~W. Lozier, B.~I. Schneider, R.~F. Boisvert, C.~W. Clark, B.~R. Miller, B.~V. Saunders, H.~S. Cohl, and M.~A. McClain, eds.
\newblock URL: \url{https://dlmf.nist.gov/}.

\bibitem[DMB{\etalchar{+}}25]{Dalzell2025QuantumAlgorithms}
Alexander~M. Dalzell, Sam McArdle, Mario Berta, Przemys{\l}aw Bienias, Chi-Fang Chen, Andr{\'a}s Gily{\'e}n, Connor~T. Hann, Michael~J. Kastoryano, Emil~T. Khabiboulline, Aleksander Kubica, Grant Salton, Samson Wang, and Fernando G. S.~L. Brand{\~a}o.
\newblock {\em Quantum Algorithms: A Survey of Applications and End-to-End Complexities}.
\newblock Cambridge University Press, 2025.
\newblock URL: \url{https://arxiv.org/abs/2310.03011}, \href {https://doi.org/10.1017/9781009639651} {\path{doi:10.1017/9781009639651}}.

\bibitem[GAW19]{GilyenArunachalamWiebe2019}
Andr{\'a}s Gily{\'e}n, Srinivasan Arunachalam, and Nathan Wiebe.
\newblock Optimizing quantum optimization algorithms via faster quantum gradient computation.
\newblock In {\em Proceedings of the Thirtieth Annual ACM-SIAM Symposium on Discrete Algorithms}, pages 1425--1444, 2019.
\newblock URL: \url{https://arxiv.org/abs/1711.00465v3}, \href {https://doi.org/10.1137/1.9781611975482.87} {\path{doi:10.1137/1.9781611975482.87}}.

\bibitem[GHB{\etalchar{+}}05]{gorski2005healpix}
Krzysztof~M Gorski, Eric Hivon, Anthony~J Banday, Benjamin~D Wandelt, Frode~K Hansen, Mstvos Reinecke, and Matthia Bartelmann.
\newblock Healpix: A framework for high-resolution discretization and fast analysis of data distributed on the sphere.
\newblock {\em The Astrophysical Journal}, 622(2):759--771, 2005.

\bibitem[IJJS26]{IyerJainJordanSomma26}
Vishnu Iyer, Siddhartha Jain, Stephen Jordan, and Rolando Somma.
\newblock Efficient quantum circuits for high-dimensional representations of {$SU(n)$} and {Ramanujan} quantum expanders, 2026.
\newblock URL: \url{https://arxiv.org/abs/2602.15180}, \href {https://arxiv.org/abs/2602.15180} {\path{arXiv:2602.15180}}.

\bibitem[Je{\v r}23]{qshtJerabek}
Emil Je{\v r}{\'a}bek.
\newblock Elementary analytic functions in {$\mathsf{VTC}^0$}.
\newblock {\em Ann. Pure Appl. Logic}, 174(6):103269, 2023.
\newblock Article 103269, 50 pp.
\newblock \href {https://doi.org/10.1016/j.apal.2023.103269} {\path{doi:10.1016/j.apal.2023.103269}}.

\bibitem[JIS{\etalchar{+}}26]{hermite2025}
Siddhartha Jain, Vishnu Iyer, Rolando~D. Somma, Ning Bao, and Stephen Jordan.
\newblock Efficient {Q}uantum {H}ermite {T}ransform.
\newblock In {\em Proceedings of the 58th Annual ACM Symposium on Theory of Computing}, STOC '26, pages 541--552, New York, NY, USA, 2026. Association for Computing Machinery.
\newblock \href {https://doi.org/10.1145/3798129.3800772} {\path{doi:10.1145/3798129.3800772}}.

\bibitem[Jor35]{jordan1935zusammenhang}
Pascual Jordan.
\newblock Der zusammenhang der symmetrischen und linearen gruppen und das mehrk{\"o}rperproblem.
\newblock {\em Zeitschrift f{\"u}r Physik}, 94:531--535, 1935.

\bibitem[JRST24]{JhaRingerSiopsisThompson2024}
Raghav~G. Jha, Felix Ringer, George Siopsis, and Shane Thompson.
\newblock Continuous-variable quantum computation of the {$O(3)$} model in {$1+1$} dimensions.
\newblock {\em Physical Review A}, 109:052412, 2024.
\newblock \href {https://arxiv.org/abs/2310.12512} {\path{arXiv:2310.12512}}, \href {https://doi.org/10.1103/PhysRevA.109.052412} {\path{doi:10.1103/PhysRevA.109.052412}}.

\bibitem[KOK{\etalchar{+}}26]{Kammerlander2026Compendium}
Philipp Kammerlander, Thomas~E. O'Brien, Robbie King, Rolando~D. Somma, M{\'a}ria Kieferov{\'a}, Brad Lackey, Alexander Schmidhuber, Siddhartha Jain, Andi Gu, Yuri Alexeev, Shouvanik Chakrabarti, Ruslan Shaydulin, Pietro~M. Posta, Guang~Hao Low, Dar Gilboa, Matthias Troyer, Barry~C. Sanders, Matthias Christandl, Elica Kyoseva, Catherine Lefebvre, and Ryan Babbush.
\newblock The compendium of super-quadratic computational quantum advantages.
\newblock arXiv:2610.32595, 2026.
\newblock URL: \url{https://arxiv.org/abs/2610.32595}, \href {https://arxiv.org/abs/2610.32595} {\path{arXiv:2610.32595}}.

\bibitem[Lin22]{Lin2022ScientificComputation}
Lin Lin.
\newblock Lecture notes on quantum algorithms for scientific computation.
\newblock arXiv:2201.08309, 2022.
\newblock URL: \url{https://arxiv.org/abs/2201.08309}, \href {https://arxiv.org/abs/2201.08309} {\path{arXiv:2201.08309}}.

\bibitem[LW18]{LowWiebe2018}
Guang~Hao Low and Nathan Wiebe.
\newblock Hamiltonian simulation in the interaction picture, 2018.
\newblock URL: \url{https://arxiv.org/abs/1805.00675}, \href {https://arxiv.org/abs/1805.00675} {\path{arXiv:1805.00675}}, \href {https://doi.org/10.48550/arXiv.1805.00675} {\path{doi:10.48550/arXiv.1805.00675}}.

\bibitem[PSBC26]{PSBC26}
Anupam Prakash, Shree~Hari Sureshbabu, Alexander Buts, and Shouvanik Chakrabarti.
\newblock An efficient quantum {Fourier} transform over {$SU(2)$}, 2026.
\newblock URL: \url{https://arxiv.org/abs/2612.17727}, \href {https://arxiv.org/abs/2612.17727} {\path{arXiv:2612.17727}}.

\bibitem[PSHC26]{prakash2026quantumalgorithmsorthogonalpolynomial}
Anupam Prakash, Shree~Hari Sureshbabu, Dylan Herman, and Shouvanik Chakrabarti.
\newblock Quantum algorithms for orthogonal polynomial transforms, 2026.
\newblock URL: \url{https://arxiv.org/abs/2610.03581}, \href {https://arxiv.org/abs/2610.03581} {\path{arXiv:2610.03581}}.

\bibitem[Sch52]{schwinger1952angular}
Julian Schwinger.
\newblock On angular momentum.
\newblock Technical Report NYO-3071, U.S. Atomic Energy Commission, 1952.
\newblock \href {https://doi.org/10.2172/4389568} {\path{doi:10.2172/4389568}}.

\bibitem[TST{\etalchar{+}}15]{THOMPSON2015316}
A.P. Thompson, L.P. Swiler, C.R. Trott, S.M. Foiles, and G.J. Tucker.
\newblock Spectral neighbor analysis method for automated generation of quantum-accurate interatomic potentials.
\newblock {\em Journal of Computational Physics}, 285:316--330, 2015.
\newblock URL: \url{https://www.sciencedirect.com/science/article/pii/S0021999114008353}, \href {https://doi.org/10.1016/j.jcp.2014.12.018} {\path{doi:10.1016/j.jcp.2014.12.018}}.

\bibitem[Wal06]{qshtWaldvogel2006}
J{\"o}rg Waldvogel.
\newblock Fast construction of the {Fej{\'e}r} and {Clenshaw--Curtis} quadrature rules.
\newblock {\em BIT Numerical Mathematics}, 46(1):195--202, 2006.
\newblock URL: \url{https://people.math.ethz.ch/~waldvoge/Papers/fejer.pdf}, \href {https://doi.org/10.1007/s10543-006-0045-4} {\path{doi:10.1007/s10543-006-0045-4}}.

\bibitem[WMC19]{willatt2019atom}
Michael~J Willatt, F{\'e}lix Musil, and Michele Ceriotti.
\newblock Atom-density representations for machine learning.
\newblock {\em The Journal of chemical physics}, 150(15), 2019.

\bibitem[Zal04]{zalka2004implementinghighdimensionalunitary}
Christof Zalka.
\newblock Implementing high dimensional unitary representations of su(2) on a quantum computer, 2004.
\newblock URL: \url{https://arxiv.org/abs/quant-ph/0407140}, \href {https://arxiv.org/abs/quant-ph/0407140} {\path{arXiv:quant-ph/0407140}}.

\end{thebibliography}

\clearpage

\appendix

\section{Technical details of the conversion to the equiangular grid}
\label{app:equiangular-grid}

Here we prove exactness of the quadrature and give the arithmetic
needed to compute the quadrature weights and cap multipliers.

\subsection{Quadrature on the equiangular grid}
\label{app:equiangular-quadrature}

The quadrature weights in Eq.~\eqref{eq:cap52-dh-weights} preserve the
inner products of spherical harmonics of degree at most $B$. Thus
$S_{B,N}$ is an isometry. We also need upper bounds on the weights to
control the rotation amplitudes and lower bounds to evaluate them to
relative precision.

\begin{lemma}[Properties of the equiangular quadrature weights]
\label{lem:cap52-dh}
Let $B\geq0$ be an integer, let $N$ be a power of two
satisfying $N\geq2B+2$, and let $\mu_s$ be the quadrature
weights defined in
Eq.~\eqref{eq:cap52-dh-weights}.
Then, for all $0\leq\ell,\ell'\leq B$, $|m|\leq\ell$,
and $|m'|\leq\ell'$, we have
\begin{align}
    \sum_s\mu_s
    \overline{Y_\ell^m(x_s)}Y_{\ell'}^{m'}(x_s)
    =\delta_{\ell,\ell'}\delta_{m,m'}.
    \label{eq:cap52-app-orthogonality}
\end{align}
Moreover, the quadrature weights satisfy
\begin{align}
    \sum_s\mu_s=4\pi.
    \label{eq:cap52-app-total-weight}
\end{align}
For every $s=(j,k)$ with $j=0$, we have $\mu_s=0$,
whereas for every $s=(j,k)$ with $1\leq j<N$, we have
\begin{align}
    \frac{4\pi}{N^3}
    \leq\mu_s
    \leq\frac{4\pi^2}{N^2}\sin\theta_j.
    \label{eq:cap52-weight-bounds}
\end{align}
\end{lemma}

\begin{proof}
The weights $q_j$ in \cref{eq:cap52-dh-weights} are the weights
of Fej\'{e}r's second quadrature rule with parameter $N$
\cite[Sec.~2]{qshtWaldvogel2006}.
The omitted endpoint $j=N$ has weight zero. The rule integrates
every polynomial $p$ of degree at most $N-2$ exactly:
\begin{align}
    \sum_{j=0}^{N-1}q_jp(\cos\theta_j)
    =\int_{-1}^1 p(z)\,dz.
    \label{eq:cap52-latitude-quadrature}
\end{align}

\textit{Discrete orthogonality.}
Since $|m'-m|\leq 2B<N$, Fourier orthogonality gives
\begin{align}
    \frac{2\pi}{N}\sum_{k=0}^{N-1}e^{i(m'-m)\varphi_k}
    =2\pi\delta_{m,m'}.
    \label{eq:cap52-longitude-orthogonality}
\end{align}
When $m=m'$, the product
$\overline{Y_\ell^m(\theta,\varphi)}Y_{\ell'}^m(\theta,\varphi)$
is a polynomial in $z=\cos\theta$ of degree at most
$\ell+\ell'\leq N-2$. Indeed, each associated Legendre
function is a constant times $(1-z^2)^{|m|/2}$ times a
polynomial of degree $\ell-|m|$. Thus the product is integrated
exactly by \cref{eq:cap52-latitude-quadrature}.
Combining the latitude and longitude sums gives the continuous
inner product of the two harmonics, which proves
\cref{eq:cap52-app-orthogonality}. Applying the latitude rule to
$p=1$ gives $\sum_j q_j=2$, hence $\sum_s\mu_s=4\pi$.

\textit{Bounds on the quadrature weights.}
Write
\begin{align}
    F_N(\theta)&=\sum_{r=0}^{N/2-1}
    \frac{\sin((2r+1)\theta)}{2r+1},
    \label{eq:cap52-sine-sum-definition}\\
    \mu_s&=\frac{8\pi}{N^2}\sin\theta_j F_N(\theta_j).
    \label{eq:cap52-weight-sine-sum}
\end{align}
In particular, $\mu_s=0$ at $j=0$. To bound the weights for the
remaining rows, we express the difference between $F_N(\theta_j)$ and
$\pi/4$ as an integral.

Fix $1\leq j<N$ and set $s_j=\sin\theta_j>0$.
Since $e^{iN\theta_j}=(-1)^j$, the finite geometric sum gives
\begin{align}
    \sum_{r=0}^{N/2-1}x^{2r}\sin((2r+1)\theta_j)
    &=\bigl(1-(-1)^jx^N\bigr)g_j(x),
    \nonumber\\
    g_j(x)&=\frac{s_j(1+x^2)}{(1-x^2)^2+4s_j^2x^2}.
    \label{eq:cap52-weight-finite-sum}
\end{align}
Integrate over $0\leq x\leq1$. On the left, each monomial integrates
to $1/(2r+1)$. On the right, we use
\[
    g_j(x)=\frac12\frac{d}{dx}
    \arctan\!\left(\frac{2s_jx}{1-x^2}\right),\qquad 0\leq x<1,
\]
so $\int_0^1 g_j(x)\,dx=\pi/4$. Hence
\begin{align}
    F_N(\theta_j)&=\frac\pi4-(-1)^j I_N(s_j),
    \qquad I_N(s_j)=\int_0^1x^Ng_j(x)\,dx.
    \label{eq:cap52-weight-positive-tail}
\end{align}
The denominator of $g_j$ equals
$s_j^2(1+x^2)^2+(1-s_j^2)(1-x^2)^2$ and is therefore at least
$s_j^2(1+x^2)^2$. Using $1+x^2\geq2x$, we obtain
\[
    0\leq I_N(s_j)\leq\frac1{2s_j}\int_0^1x^{N-1}\,dx
    =\frac1{2Ns_j}.
\]
By concavity of sine on $[0,\pi/2]$,
\begin{align}
    s_j\geq\sin(\pi/N)\geq2/N.
    \label{eq:cap52-minimum-latitude-sine}
\end{align}
Thus $I_N(s_j)\leq1/4$, and
\begin{align}
    \frac14<\frac{\pi-1}{4}\leq F_N(\theta_j)
    \leq\frac{\pi+1}{4}<\frac\pi2.
    \label{eq:cap52-sine-sum-bounds}
\end{align}
Substituting in Eq.~\eqref{eq:cap52-weight-sine-sum} gives
\[
    \frac{4\pi}{N^3}\leq\frac{2\pi}{N^2}\sin\theta_j
    \leq\mu_s\leq\frac{4\pi^2}{N^2}\sin\theta_j.
\]
This proves positivity and the required bounds.

\end{proof}

\subsection{Evaluating the cap multipliers and quadrature weights}

\paragraph{Cap multipliers.}
Cap averaging multiplies each degree-$\ell$ spherical harmonic by
$\lambda_\ell$. We correct for this factor with a rotation controlled
by $\ell$, so we need to show that $\lambda_\ell$ stays away from zero
and that we can compute it efficiently.

\begin{lemma}\label{lem:cap52-correction-evaluation}
For each $\ell\le B$, the multiplier in
\cref{eq:cap52-correction-definition} lies in $[191/192,1]$.
It can be evaluated coherently to additive error $\eta$ with
gate and qubit counts polynomial in $\log(B+2)+\log(1/\eta)$.
\end{lemma}
\begin{proof}
On a unit sphere the area element of a zonal integral is
$2\pi\,d(x\cdot y)$. Substituting
$v=2(1-x\cdot y)/r^2$ in the cap integral verifies that
$\kappa$ has mass one and gives
\cref{eq:cap52-correction-definition}.
Expanding $P_\ell(1-r^2v/2)$ about $1$ and integrating against
$2(1-v)$ gives $\lambda_\ell=\sum_{a=0}^\ell t_a$, where
\[
    t_0=1,\qquad
    t_{a+1}=-\frac{(\ell-a)(\ell+a+1)r^2}
                     {4(a+1)(a+3)}\,t_a .
\]
As $\ell(\ell+1)\le N^2/4$ and $r=1/(2N)$, each ratio has
magnitude at most $1/192$. The terms alternate, which yields
the stated bounds and allows truncation after $O(\log(1/\eta))$
terms. We carry out the recurrence with rational numbers. Their bit length is polynomial in $\log N+\log(1/\eta)$; terms past $\ell$ can be set
to zero. Computing the flag rotation from this value is
well-conditioned since $1/(2\lambda_\ell)$ stays below $3/4$.
Reversible compute, rotate and uncompute clears the work registers.
\end{proof}

\paragraph{Quadrature weights and controlled rotations.}

The rotations of \cref{sec:cap52-implementation} require the
quadrature weights $q_j$ and $\mu_s$ to relative precision. We first
record the arithmetic used in their computation and then show how
to avoid summing all $N/2$ terms of \eqref{eq:cap52-dh-weights}.

\begin{lemma}[Finite arithmetic and controlled rotations]
\label{lem:cap52-arithmetic}
Let $p,s\geq1$ be integers, and consider rational inputs
whose numerators and denominators have at most $s$ bits.
Addition, multiplication, and comparison of these inputs
can be performed exactly using a number of Boolean
operations and working bits polynomial in $s$.
Their quotients, for divisors of absolute value at least
$2^{-s}$, and the square roots of nonnegative inputs can
be approximated by dyadic numbers to absolute error at most
$2^{-p}$ with cost polynomial in $p+s$.
The same polynomial bound applies to the following
computations:
\begin{enumerate}
    \item dyadic intervals of width at most $2^{-p}$
    containing $\pi$, or the sine and cosine of a
    rational multiple of $\pi$ in a fixed bounded interval;
    \item the angle $2\arccos a$ for a rational $a\in[0,3/4]$,
    and $\arctan r$ for a rational $r\in[0,1]$.
\end{enumerate}
These computations admit reversible implementations that
preserve the input words and return their intermediate
registers to zero after copying the output words.
Their loop lengths depend only on $p$ and $s$.
If a rotation angle is computed with absolute error
at most $\delta$, the corresponding controlled
$R_y$ rotation can be implemented with operator-norm
error at most $\delta/2$, uniformly over its control
labels, while returning the arithmetic registers to zero.
\end{lemma}

\begin{proof}
Use integer arithmetic for the rational operations, bisection for
square roots, and the polynomial-time elementary-function
algorithms of \cite[Secs.~3 and~5]{qshtJerabek}. Enclosing intervals
follow by evaluating a few bits more accurately and rounding the
two ends outwards. A divisor of magnitude at least $2^{-s}$ stays
at least $2^{-s-1}$ under perturbations of size $2^{-s-1}$, and
$|\sqrt x-\sqrt{x'}|\le\sqrt{|x-x'|}$ for $x,x'\ge0$. Thus these
operations need only polynomially many precision bits.

Use reversible compute, copy and uncompute
\cite{qshtBennett1973} to clear scratch space. For a rotation,
apply the commuting $R_y$ rotations specified by the signed place
values of the angle word, then uncompute the word. For any two
angles the operator-norm difference is
$2|\sin((\beta-\beta')/4)|\le|\beta-\beta'|/2$. Since the control
labels are unchanged, the uniform error bound follows.
\end{proof}

We use these routines to compute individual weights to relative
accuracy without summing all $N/2$ frequencies.

\begin{lemma}[Efficient evaluation of the quadrature weights]
\label{lem:cap52-weight-evaluation}
Let $N=2^n\geq2$, $0\leq j<N$, and $0<\eta\leq1/2$.
There are uniform reversible circuits that, given the row
label $j$ and initialized output registers, return dyadic
approximations to $q_j$, $\mu_{jk}$, and their square roots
with relative error at most $\eta$ for every $j>0$.
For $j=0$, all four quantities are returned as zero exactly.
The row label is preserved, and all intermediate arithmetic
registers can be returned to zero.
The gate count and number of working qubits are polynomial
in $\log N+\log(1/\eta)$.
\end{lemma}

\begin{proof}
For $j=0$ return zero. Otherwise, by \eqref{eq:cap52-dh-weights},
it suffices to estimate $\sin\theta_j$ and the sum $F_N(\theta_j)$
of \eqref{eq:cap52-sine-sum-definition}.

Separate frequency one and group the remaining odd frequencies
in dyadic intervals $R\le\nu<2R$, $R=2,4,\ldots,N/2$.
On each interval replace $1/\nu$ by
$(2R)^{-1}\sum_{a=0}^{p-1}(1-\nu/(2R))^a$.
The error per term is at most $2^{-p}/\nu$, hence at most
$2n2^{-p}$ in the full sine sum. With $M=R/2$ and
$\nu=2R-1-2t$, the contribution of this interval is
\[
    \frac14\operatorname{Im}
    \bigl(e^{i(2R-1)\theta_j} H_M(P_R)\bigr),\qquad
    P_R(X)=\sum_{a=0}^{p-1}\left(\frac1{2R}+\frac X2\right)^a,
\]
where $z=e^{-2i\theta_j}$ and
$H_m(P)=m^{-1}\sum_{t=0}^{m-1}P(t/m)z^t$.
Pairing indices $t$ and $t+m/2$ gives
\[
    H_m(P)=H_{m/2}\!\left(\tfrac12P(X/2)
        +\tfrac12 z^{m/2}P((1+X)/2)\right).
\]
After $\log_2 M$ steps evaluate the resulting polynomial at zero.

The sum of the absolute values of the coefficients of $P_R$ is
$P_R(1)\le4$. Both substitutions in the recursion are contractions
in this coefficient norm, so each step is a contraction whenever
the phase has modulus at most one. Approximate each phase to
error $\delta=2^{1-b}$ by taking the point nearest zero in each
dyadic interval of width $2^{-b}$ for its real and imaginary parts.
The rounded phase has modulus at most one. The phase arguments are
integer multiples of $\pi/N$ reduced modulo $2\pi$, so
\cref{lem:cap52-arithmetic} applies. Each replacement contributes
at most $2\delta$ in coefficient norm, and the outer phase at most
$4\delta$ before the factor $1/4$. Over all intervals the resulting
error is at most $n^2\delta$. With dyadic phases, the coefficient
operations are exact: the initial coefficients use $O(np)$
fractional bits, and each step adds $O(p+b)$ bits. Thus the
$O(n^2)$ coefficient updates cost $\poly(n,p,b)$.

Choose $p=\lceil\log_2(128n/\eta)\rceil$ and
$b=\lceil\log_2(256n^2/\eta)\rceil$. Compute the separate sine term
to error $\eta/(16N)$. The three errors above sum to less than
$\eta/16$. Since $F_N(\theta_j)>1/4$, $\sin\theta_j\ge2/N$ and
$\pi>3$, evaluating $\pi$ to error $\eta/16$ gives relative errors
at most $\eta/4$, $\eta/32$ and $\eta/48$ in the three factors of
the weight formula. Their exact dyadic products have relative
error less than $\eta/2$. Taking a square root cannot increase
relative error, and both true square roots are at least $N^{-2}$.
Computing the square roots to absolute error $\eta/(4N^2)$
therefore gives relative error at most $\eta$. The bounds on
precision and loop lengths are uniform in $j$. Reversible
compute, copy and uncompute preserves $j$ and clears the scratch
registers.
\end{proof}

\end{document}